\documentclass[journal]{IEEEtran}
\IEEEoverridecommandlockouts
\usepackage{amsmath,amssymb,amsfonts,bm}
\usepackage{graphicx}
\usepackage{xcolor,comment}
\graphicspath{{Figures/}}
\usepackage{booktabs}
\usepackage[caption=false]{subfig}
\usepackage{tikz}
\usetikzlibrary{arrows.meta,positioning,calc,patterns,decorations.pathmorphing,decorations.pathreplacing,shapes.geometric}
\usepackage{cite}
\usepackage[colorlinks=true,linkcolor=blue,citecolor=blue,urlcolor=blue]{hyperref}

\usepackage{booktabs}
\usepackage{multirow}
\usepackage{xcolor}

\newcommand{\Id}{\mathbf{I}}
\newcommand{\Yb}{\mathbf{Y}}

\newcommand{\Acas}{\mathbf{A}}
\newcommand{\Cay}{\mathbf{C}}
\newcommand{\Tg}{\mathbf{T}}
\newcommand{\Tm}{\widetilde{\mathbf{T}}}
\newcommand{\Fb}{\mathbf{F}}
\newcommand{\Qb}{\mathbf{Q}}

\newcommand{\norm}[1]{\lVert#1\rVert}
\newcommand{\diag}{\operatorname{diag}}

\newcommand{\adj}{\operatorname{adj}}
\newcommand{\tr}{\operatorname{tr}}

\begin{document}

\title{Synthesis of Nonlocal Metasurfaces\\ Using Cascaded Local Metasurfaces}

\author{Ziqi~Liu,~\IEEEmembership{Member,~IEEE,}
        S.~H.~Lui, Mario~Phaneuf,~\IEEEmembership{Member,~IEEE,}
        Felix Gallardo Roque,~\IEEEmembership{Graduate Student Member,~IEEE,}
        and Puyan~Mojabi,~\IEEEmembership{Member,~IEEE}%
\thanks{Ziqi Liu, Felix Gallardo Roque, and Puyan Mojabi are with the Department of Electrical and Computer Engineering, University of Manitoba, Winnipeg, MB, Canada.}%
\thanks{S. H. Lui is with the Department of Mathematics,
University of Manitoba, Winnipeg, MB, Canada.}%
\thanks{Mario Phaneuf is with the Department of Electrical,
Computer and Software Engineering, Ontario Tech University,
Oshawa, ON, Canada.}%
\thanks{This work has been submitted to the IEEE for possible publication. Copyright may be transferred without notice, after which this version may no longer be accessible.}
}

\maketitle
\begin{abstract}
This paper considers a hypothetical nonlocal metasurface with arbitrarily prescribed electromagnetic properties. It then determines a cascaded system of local metasurfaces that emulates the same nonlocal properties. The resulting cascade is \emph{equivalent} to the hypothetical nonlocal metasurface in the sense that they both have identical scattering responses under \emph{any} incident fields. Mathematically, this therefore constitutes an operator equivalence rather than an equivalence under a specific field transformation. Before addressing the nonlocal operator synthesis problem, two other results are established to lay the groundwork.  Firstly, it is proved that the range of attainable nonlocal operators using a cascade of two local metasurfaces is limited. Secondly, it is shown that three-metasurface cascades can realize nonlocal operators that are not achievable by two-metasurface cascades. Building on these two results, the nonlocal operator synthesis approach is formulated as an optimization problem wherein the number of local metasurfaces in the cascade is progressively increased to realize the prescribed nonlocal operator. Finally, the synthesized cascades are tested under multiple incidence angles and validated using two independent solvers. The scope of this paper is limited to reciprocal, lossless, and passive metasurfaces under two-dimensional transverse electric propagation.
\end{abstract}


\section{Introduction}
\label{sec:intro}
\IEEEPARstart{M}{etasurfaces} are electrically thin structures whose surface properties can be engineered to control electromagnetic fields~\cite{chen2016review,achouri2018design}. They have been used for wavefront manipulation and antenna radiation pattern control~\cite{epstein2016cavity,Wang2021lowprofile,pfeiffer2013metamaterial,ChenBeamShaping}, and many other applications such as impedance matching~\cite{DorrahImpedance} and absorption~\cite{YounesAbsorbing,liu2021on}.  The equivalent zero-thickness boundary conditions associated with metasurfaces can be broadly  classified as local or nonlocal. Local metasurfaces are those whose induced surface polarization densities at a given point on the metasurface are related to the electromagnetic fields at the same point. Most of the metasurfaces reported in the literature are either local or modeled as local through the introduction of magnetoelectric coupling terms~\cite[Eq. S13]{chiral2}. The generalized sheet transition conditions (GSTCs), which represent zero-thickness metasurface boundary conditions, take a pointwise form for local metasurfaces as in \cite{achouri2015general}; that is, all the quantities in the local GSTCs are evaluated at the same point. On the other hand, if the surface polarization densities at a given point also depend on the electromagnetic fields at other points along the metasurface, the metasurface is called \emph{nonlocal}. In such cases, induced surface polarization densities are linked to the electromagnetic fields through integral operators with their kernels representing the nonlocal surface properties. In such cases, the GSTCs take the integral form as in~\cite{GuptaSpatiallyDispersive1,GuptaSpatiallyDispersive3}. Nonlocal metasurfaces provide designers with more degrees of freedom and can therefore enable more advanced functionalities, such as wave-based computation~\cite{AluEnghetaMetagrating,MarioRSL2026,AluNonlocal2018} and spatial and frequency filtering~\cite{Abdipour2024WireGrid}.

It has been recently shown that a cascaded local metasurface system can be mapped to an equivalent nonlocal metasurface~\cite{Peyman2024equivalent, Phaneuf2025Mapping, Phaneuf2026Improved, Dugan2025Map}. This equivalence arises because propagation across the spacing between the local metasurfaces, which involves multiple reflections between them, couples different metasurface unit cells, thus emulating a nonlocal response. It is important to note that the mappings presented in~\cite{Peyman2024equivalent, Phaneuf2025Mapping, Phaneuf2026Improved,Dugan2025Map} hold for \emph{arbitrary} incident fields. Therefore, it is an equivalence between two operators: (i) a cascaded local metasurface system operator and (ii) a nonlocal metasurface operator. This is referred to as `operator' in the sense that the metasurface operates on an incoming incident field and generates a response. This operator equivalence is in contrast to field-transformation equivalence that is restricted to a specific incident field. As will be clarified later, once the surface properties of the metasurface are known, the associated operator can be constructed. 

Herein, the mapping presented in \cite{Peyman2024equivalent, Phaneuf2025Mapping, Phaneuf2026Improved,Dugan2025Map} is referred to as \emph{forward} mapping in the sense that it takes a cascaded local metasurface system and yields an equivalent nonlocal metasurface. Although \cite{Peyman2024equivalent, Phaneuf2025Mapping, Phaneuf2026Improved,Dugan2025Map} establish a procedure for the forward mapping, they do not provide a procedure for the \emph{reverse} mapping. The reverse mapping begins with a desired nonlocal metasurface operator and aims to synthesize a cascaded local metasurfaces system to realize the desired nonlocal operator. Similar to forward mapping, the reverse mapping is concerned with synthesizing operators; thus, the resulting system of cascaded local metasurfaces must remain equivalent to the single nonlocal metasurface for any incident fields. 

To the best of our knowledge, existing cascaded local metasurface synthesis methods have been developed to realize a specific field transformation under a prescribed incident field. They therefore do not constitute reverse mapping in the operator sense. Examples include the methods presented in \cite{Raeker2019Compound,Dorrah2018Bianisotropic,Brown2022Cascaded,Ataloglou2020Design,mariocascaded2024,JayeshExperiment}. A recent abstract presents a preliminary investigation into this reverse mapping~\cite{MarioAPS2026}. In addition, all the above works primarily consider cascades of two local metasurfaces which, as will be proved, are often not sufficient to realize a nonlocal metasurface operator. 

To address this research gap, we develop a reverse mapping technique to emulate desired nonlocal properties using cascaded local metasurfaces. This is pursued under operator equivalence which requires that the scattering response of the hypothetical nonlocal metasurface remains identical to that of the cascaded local metasurface system under any incident fields.  For practical reasons including ease of future fabrication and power efficiency, we limit ourselves to reciprocal lossless and passive metasurfaces under two-dimensional (2D) transverse electric (TE) propagation. To this end, this paper presents three contributions:
\begin{enumerate}
\item A necessary condition is derived to check whether or not a prescribed nonlocal operator can be realized by a cascade of two local metasurfaces with a fixed separation.
\item It is proved that a cascade of three local metasurfaces can realize nonlocal operators that are not achievable by a cascade of two local metasurfaces with the same footprint. 
This result motivates investigating cascades with additional local metasurfaces for the synthesis of more complex nonlocal metasurface operators
\item The reverse mapping is then cast as a nonlinear optimization problem that determines the properties of cascaded local metasurfaces to realize a desired nonlocal metasurface operator. 
\end{enumerate}

The paper is structured as follows. Section~\ref{sec:form} is mainly concerned with defining the metasurface operator based on metasurface properties. This section establishes this operator for single metasurfaces, whether  local or nonlocal. Section~\ref{sec:layers} extends this concept for cascaded local metasurfaces to yield an overall operator for the cascaded system.  This section also shows that  cascades of two local metasurfaces cannot realize arbitrary nonlocal responses. It also shows how a third metasurface can alleviate this constraint. Section~\ref{sec:synth} formulates the reverse mapping problem, and Section~\ref{sec:num} presents the numerical results using two independent solvers. Finally, the appendices provide supporting derivations and more detailed clarifications.

\section{Formulation}
\label{sec:form}
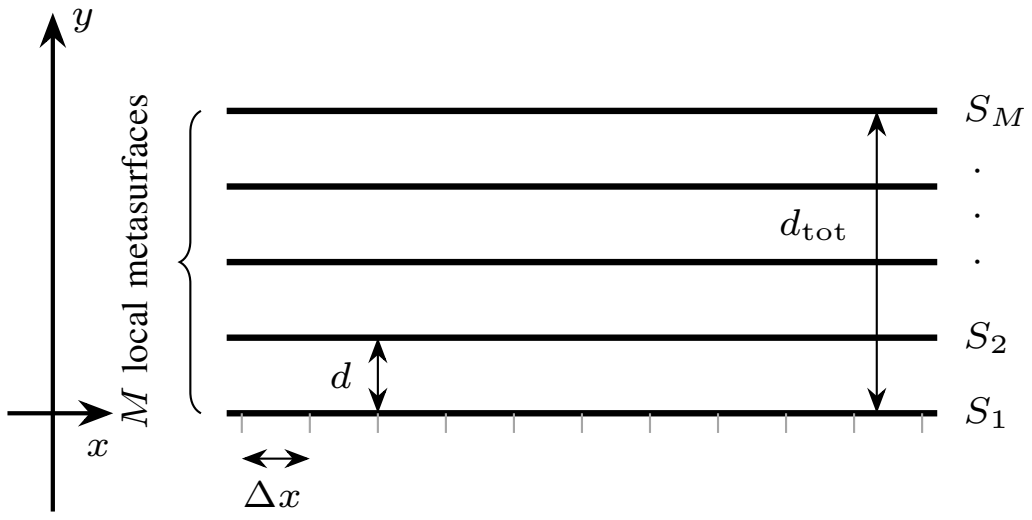
\begin{figure}[t!]
\centering
\begin{tikzpicture}[x=1cm,y=1cm,>=Stealth,font=\scriptsize]
\foreach \k in {0,1,2,3,4} {\draw[very thick,black] (-2.55,{\k*0.5}) -- (2.15,{\k*0.5});}
\node[right] at (2.2,0)   {$S_1$};
\node[right] at (2.2,0.5) {$S_2$};
\node[right] at (2.25,1.0) {$\cdot$};
\node[right] at (2.25,1.3) {$\cdot$};
\node[right] at (2.25,1.6) {$\cdot$};
\node[right] at (2.2,2.0) {$S_M$};
\draw[decorate,decoration={brace,amplitude=4pt}] (-2.72,0) -- (-2.72,2.0);
\node[rotate=90,anchor=south,align=center] at (-2.95,1.0) {$M$ local metasurfaces};
\draw[<->] (-1.55,0)--(-1.55,0.5);  \node[left] at (-1.6,0.25) {$d$};
\draw[<->] (1.75,0)--(1.75,2.0);    \node[left] at (1.7,1.25) {$d_{\rm tot}$};
\foreach \i in {-2.45,-2.0,...,2.05} {\draw[gray!70] (\i,-0.13)--(\i,0);}
\draw[<->] (-2.45,-0.3)--(-2.0,-0.3); \node[below] at (-2.25,-0.33) {$\Delta x$};
\draw[->,thick] (-3.7,-0.65)--(-3.7,2.65); \node[left] at (-3.3,2.6) {$y$};
\draw[->,thick] (-4,0)--(-3.3,0); \node[below] at (-3.4,-0.05) {$x$};
\end{tikzpicture}
\caption{Geometry of the cascaded  metasurface system. The cascade contains $M$ local metasurfaces, each consisting of $N_c$ cells with unit cell size $\Delta x$, and has a total separation $d_{\rm tot}$. We assume equally spaced layers; thus, the gap spacing is $d=d_{\rm tot}/(M-1)$.}
\label{fig:setup}
\end{figure}

Let us consider 2D TE fields that are invariant along $z$, with electric and magnetic fields being denoted by $\bm E=\hat{\bm z}E_z$ and $\bm H=\hat{\bm x}H_x+\hat{\bm y}H_y$, respectively. An $\exp(j\omega t)$ time convention is assumed. As shown in Fig.~\ref{fig:setup}, the cascade consists of $M\geq2$ equally spaced local metasurfaces arranged along the $y$-direction, with each metasurface lying in a plane of constant $y$. The gaps and exterior regions are in free space. The first and last metasurfaces are separated by $d_{\rm tot}$. Each metasurface is discretized into $N_c$ unit cells with the size of $\Delta x$, giving an aperture length $L=N_c\Delta x$. The surface properties of each metasurface can be nonuniform; i.e., each metasurface can be spatially modulated.

\subsection{Spatial and Spectral Domain Fields}
\label{sec:fields}
The total tangential electric and magnetic fields at a transverse plane (i.e., `$y=\textrm{const}$' plane) are collected into the so-called complex ($\mathbb{C}$) state vector defined as
\begin{equation}
\bm w \triangleq
\begin{bmatrix}
    \bm e\\
    \bm h
\end{bmatrix}
\in\mathbb C^{2N_c},
\label{eq:state}
\end{equation}
where the $p$th element of the vectors $\bm e$ and $\bm h$ are
\begin{equation}
    \bm e(p)=E_z(x_p,y=\textrm{const}),\textrm{ }
    \bm h(p)=\eta_0H_x(x_p,y=\textrm{const}).
\label{eq:field_samples}
\end{equation}
In the above equations, $p=1,\ldots,N_c$ is the index of the unit cell, and $x_p=x_0+(p-1)\Delta x$ denotes the $p$th unit cell location along the $x$ axis. Moreover, $\eta_0$ denotes the free-space impedance. The dependence on $y$ is omitted on the left-hand side of these equations for brevity. These total fields include contributions from multiple reflections within the cascade.

Propagation through each homogeneous gap (i.e., separation between two consecutive metasurfaces) is evaluated in the spectral domain using the discrete Fourier transform (DFT). The $N_c$-point DFT assumes that the sampled transverse fields are periodically extended with period $L$, which denotes the metasurface aperture length. The operator synthesis is performed within this representation. The sampled fields are transformed to the spectral domain as
\begin{equation}
    \widetilde{\bm e}=\Fb\bm e,\qquad
    \widetilde{\bm h}=\Fb\bm h,\qquad
    \Fb(n,p)=\frac{1}{\sqrt{N_c}}e^{-jk_{x,n}x_p},
\label{eq:dft}
\end{equation}
where $\Fb\in\mathbb C^{N_c\times N_c}$ is the DFT matrix and $\Fb(n,p)$ denotes the element in the $n$th row and $p$th column of the matrix $\Fb$. The discrete transverse wavenumbers are
\begin{equation}
    k_{x,n}=\frac{2\pi n}{N_c\Delta x},\textrm{ }
    n \in \mathcal{N} =\bigg\{-\left\lfloor\frac{N_c}{2}\right\rfloor,
    \ldots,
    \left\lceil\frac{N_c}{2}\right\rceil-1\bigg\},
\label{eq:kx_grid}
\end{equation}
where $n$ denotes the Fourier mode index and $k_0$ is the free-space wavenumber. We denote the Fourier index set in \eqref{eq:kx_grid} by $\mathcal N$. Also, with the $1/\sqrt{N_c}$ normalization in (\ref{eq:dft}), $\Fb$ is unitary and satisfies $\Fb^{-1}=\Fb^{\mathrm H}$ where the superscripts `$-1$' and `H' denote the inverse and Hermitian operators, respectively. See Appendix~\ref{app:dft} for a brief review of the operator $\Fb$. Also, note that~\eqref{eq:kx_grid} assumes a strictly periodic DFT representation over the aperture, corresponding to a zero transverse wavenumber offset, $k_{x,0}=0$. Appendix~\ref{app:kx0} shows that this assumption provides a reasonable approximation for large-aperture metasurfaces. In Section~\ref{sec:num}, we also employ an integral equation (IE) solver with GSTCs, hereafter referred to as the IE-GSTC solver~\cite{MarioOJAP2025,GuptaFWD1,GuptaFWD2}, to independently verify the results by simulating the finite-aperture of metasurfaces without relying on this approximation.

For each transverse mode, the corresponding longitudinal wavenumber is
\begin{equation}
    k_{y,n}=
    \begin{cases}
    \sqrt{k_0^2-k_{x,n}^2},& |k_{x,n}|\leq k_0,\\
    -j\sqrt{k_{x,n}^2-k_0^2},& |k_{x,n}|>k_0,
    \end{cases}
\label{eq:branch}
\end{equation}
where $k_0$ denotes the free-space wavenumber. The discrete spectrum can include both propagating and evanescent modes. For $|k_{x,n}|>k_0$, the negative imaginary branch ensures that the forward evanescent field decays in the direction of  $+\hat{y}$.

\subsection{Metasurface Field Transformation}
\label{sec:gstc}
Both the nonlocal metasurface and each of the local metasurfaces in the cascade can be described using GSTCs~\cite{achouri2015general,Phaneuf2026Improved}. The differences will be described as below.

\subsubsection{Nonlocal Metasurfaces}
For the 2D TE fields considered here, let $e(x)=E_z(x)$ and $h(x)=\eta_0H_x(x)$ at the sheet plane. The nonlocal GSTCs are given by~\cite{Mario2025Reconciling,GuptaSpatiallyDispersive1}
\begin{equation}
\begin{aligned}
    -\Delta e(x)&=jk_0\int_{S}\big[\chi_{\rm me}(x,x')e_{\rm av}(x')+\\
    &\qquad\qquad\qquad\qquad\chi_{\rm mm}(x,x')h_{\rm av}(x')\big]\,\mathrm dx',\\
    -\Delta h(x)&=jk_0\int_{S}\big[\chi_{\rm ee}(x,x')e_{\rm av}(x')+\\
    &\qquad\qquad\qquad\qquad\chi_{\rm em}(x,x')h_{\rm av}(x')\big]\,\mathrm dx'.
\end{aligned}
\label{eq:gstc_nonlocal}
\end{equation}
In the above equations, $\Delta\psi(x)=\psi^+(x)-\psi^-(x)$ denotes the field difference between the output and input sides of the metasurface. Herein, the superscripts `$+$' and `$-$' denote the sides of larger and smaller $y$, respectively; e.g., corresponding to $y\!=\!0^{\pm}$ for the metasurface located on $y\!=\!0$. In addition,  $\psi_{\rm av}(x)=[\psi^+(x)+\psi^-(x)]/2$ denotes the average field, where $\psi\in\{e,h\}$.  The  metasurface aperture is denoted by $S$. Note that the four kernels of the above integrals, referred to as surface susceptibility kernels and denoted by $\chi_{\rm pq}(x,x')$, represent the nonlocal properties since they link the response at the observation point $x$ to the fields at different locations (i.e., different $x'$) along the metasurface $S$.  

The metasurface aperture is discretized into $N_c$ unit cells, with the field approximated as constant within each cell. In the discrete domain, the surface susceptibility kernels, e.g., $\chi_{\rm ee}(x,x')$, become surface susceptibility matrices, e.g., $\bm{\chi}_{\rm ee}$, with their $(\ell, m)$ entry ($\ell$th row and $m$th column) being
\begin{equation}
    \bm{\chi}_{\rm pq}(\ell, m)\!
    =\!\int_{\Delta x_m}\!\chi_{\rm pq}(x_\ell,x')\,\mathrm dx',
    \quad {\rm pq}\in\{{\rm ee,em,mm,me}\},
\label{eq:kernel_discrete}
\end{equation}
where $\Delta x_m$ is the aperture interval occupied by the $m$th unit cell.

Considering the discretized form of (\ref{eq:gstc_nonlocal}), and using the state vector in~\eqref{eq:state}, the GSTCs can be compactly written as
\begin{equation}
    \bm w^--\bm w^+=\mathbf X(\bm w^-+\bm w^+),
\label{eq:gstc}
\end{equation}
where the property matrix $\mathbf X$ consists of four block surface susceptibility matrices as
\begin{equation}
\mathbf X=\frac{jk_0}{2}
\begin{bmatrix}
    \boldsymbol{\chi}_{\rm me}&\boldsymbol{\chi}_{\rm mm}\\
    \boldsymbol{\chi}_{\rm ee}&\boldsymbol{\chi}_{\rm em}
\end{bmatrix}.
\label{eq:X}
\end{equation}
For a nonlocal metasurface, the susceptibility matrices are generally non-diagonal. In the discrete model, reciprocity and losslessness are imposed
by requiring that
$\boldsymbol{\chi}_{\rm ee}$ and $\boldsymbol{\chi}_{\rm mm}$ are real and symmetric, while $\boldsymbol{\chi}_{\rm me}$ and $\boldsymbol{\chi}_{\rm em}$ are purely imaginary and satisfy $\boldsymbol{\chi}_{\rm me}=-\boldsymbol{\chi}^{\mathrm T}_{\rm em}$ where `T' denotes the transpose operator~\cite{Phaneuf2026Improved}. 
Consequently, the property matrix $\mathbf X$ can be parameterized as
\begin{equation}
\mathbf X=
\begin{bmatrix}
    \mathbf G&j\mathbf U\\
    j\mathbf V&-\mathbf G^{\mathrm T}
\end{bmatrix},
\label{eq:blocks}
\end{equation}
where these real ($\mathbb{R}$) matrices have the following dimensions
\begin{equation}
    \mathbf G\in\mathbb R^{N_c\times N_c},\quad
    \mathbf U=\mathbf U^{\mathrm T}\in\mathbb R^{N_c\times N_c},\quad
    \mathbf V=\mathbf V^{\mathrm T}\in\mathbb R^{N_c\times N_c}.
\label{eq:lossless_reciproal}
\end{equation}
This parameterization enforces reciprocity and losslessness and contains $2N_c^2+N_c$ independent real parameters. 

Rearranging~\eqref{eq:gstc} gives the field transformation across the metasurface as
\begin{equation}
    \bm w^+=\Cay(\mathbf X)\bm w^-,\qquad
    \Cay(\mathbf X)=(\Id+\mathbf X)^{-1}(\Id-\mathbf X),
\label{eq:cayley}
\end{equation}
where $\Cay(\mathbf X)$ denotes the operator (matrix) that links the tangential fields on one face of the metasurface to those on the other face. This is under the assumption that $\Id+\mathbf X$ is invertible where $\mathbf I$ is the identity matrix.\footnote{Under our 2D TE assumption, the matrix $\Id+\mathbf X$ for local metasurfaces becomes singular when the reciprocal, lossless, and passive metasurface is  backed by a perfect electric conductor (PEC), thus being fully reflective. Under this condition, $\chi_{\rm mm}$ vanishes and magnetoelectric coupling coefficients $\chi_{\rm em}$ and $\chi_{\rm me}$ take the values of $\pm \frac{2j}{k_0}$~\cite[Eqs. 1-4]{MaxCAMA}. Since we require some transmission, PEC-backed metasurfaces are not considered herein and accordingly we assume $\Id+\mathbf X$ is invertible.} Note that $\Cay(\mathbf X)$ is the well-known Cayley transformation of $\mathbf X$ in linear algebra.

\subsubsection{Local Metasurfaces}
For a local metasurface, the susceptibility kernels reduce to
\begin{equation}
    \chi_{\rm pq}(x,x')=\chi_{\rm pq}(x)\delta(x-x'),
\label{eq:local_kernel}
\end{equation}
where $\delta(\cdot)$ is the Dirac delta function. Thus, the response at each position depends only on the fields at the same location. Accordingly, $\mathbf G$, $\mathbf U$, and $\mathbf V$ in~\eqref{eq:blocks} become diagonal matrices, giving $3N_c$ independent real parameters per metasurface. (For further simplification of \eqref{eq:cayley} for local metasurfaces, see Appendix~\ref{app:simplification}.)

\subsection{Metasurface Operator}
Hereinafter, we refer to $\Cay(\mathbf X)$ as the metasurface operator or simply the operator. Note that both nonlocal and local metasurfaces can be described by $\Cay(\mathbf X)$ operator in~\eqref{eq:cayley}. The difference between nonlocal and local metasurface operators is then represented in the structure of the property matrix $\mathbf X$. For local metasurfaces, $\mathbf X$ consists of four diagonal matrix blocks, whereas for nonlocal metasurfaces these blocks do not have to be diagonal. When we discuss nonlocal metasurface operators, we use $\Cay(\mathbf X_{\textrm{nonloc}})$ for clarity. Finally, note that for a single metasurface, if the operator $\mathbf A = \Cay(\mathbf X)$ is known, the metasurface property matrix $\mathbf X$ can be obtained using 
\begin{equation}
    \mathbf X = (\mathbf I + \mathbf A)^{-1} (\mathbf{I} - \mathbf A).
    \label{eq:Xrecovery}
\end{equation}
The above focused on the operator associated with a single metasurface, whether local or nonlocal. The next section examines the operator associated with a cascade of local metasurfaces, which might be for example referred to as operator of a three-metasurface cascade.

\subsection{Matrix Notation 
\texorpdfstring{$[\mathbf{A}]_{\ell m}$}{}}
\label{subsec:matrixnotation}
Throughout the paper, we use the notation $[\mathbf{A}]_{\ell m}$ that can be described as follows. As shown in the next two equations, $[\mathbf{A}]_{\ell m}$ extracts a $2\times 2$ matrix from $\mathbf{A}$ to represent the contributions of the electric and magnetic fields at a specific location ($m$) on one side  to the electric and magnetic fields at a specific location ($\ell$) on another side. That is, considering (\ref{eq:cayley}) which can be written as
\begin{equation}\resizebox{0.95\columnwidth}{!}{$
\begin{bmatrix}
    e_1^+\\
    \vdots\\
    \fcolorbox{black}{yellow}{$e_\ell^+$}\\
    \vdots\\
    e_{N_c}^+\\[6pt]
    h_1^+\\
    \vdots\\
    \fcolorbox{black}{yellow}{$h_\ell^+$}\\
    \vdots\\
    h_{N_c}^+
\end{bmatrix}
=
\underbrace{\begin{bmatrix}
\cdots & \cdots & \cdots & \cdots &
    \cdots \\
    \vdots & \cdots & \cdots & \cdots & \vdots\\
    \cdots & \boxed{\mathbf A(\ell,m)} & \cdots &
    \boxed{\mathbf A(\ell,N_c+m)} & \cdots\\
    \vdots & \vdots & \ddots & \vdots & \vdots\\
    \cdots & \boxed{\mathbf A(N_c+\ell,m)} & \cdots &
    \boxed{\mathbf A(N_c+\ell,N_c+m)} & \cdots\\
    \vdots & \cdots & \cdots & \cdots & \vdots\\
    \cdots & \cdots & \cdots & \cdots &
    \cdots
\end{bmatrix}}_{\mathbf{A}}
\begin{bmatrix}
    e_1^-\\
    \vdots\\
    \fcolorbox{black}{cyan!20}{$e_m^-$}\\
    \vdots\\
    e_{N_c}^-\\[6pt]
    h_1^-\\
    \vdots\\
    \fcolorbox{black}{cyan!20}{$h_m^-$}\\
    \vdots\\
    h_{N_c}^-
\end{bmatrix} $},
\label{eq:matrix_mapping}
\end{equation}
we have the following $2\times 2$ matrix that extracts the field contributions of the $m$th unit cell toward the $\ell$th unit cell:
\begin{equation}
    [\mathbf{A}]_{\ell m} = \begin{bmatrix}
        \mathbf A(\ell,m) & \mathbf A(\ell,N_c+m)\\
        \mathbf A(N_c+\ell,m) & \mathbf A(N_c+\ell,N_c+m)
    \end{bmatrix}.
\end{equation}
Therefore, $(e_{\ell}^+,h_{\ell}^+)$ can be described as the summation of the contributions of all the unit cells on the other side as
\begin{equation}
    \begin{bmatrix}
        e_{\ell}^+ \vspace{2pt} \\  h_{\ell}^+
    \end{bmatrix} = \sum_{m=1}^{N_c} [\mathbf{A}]_{\ell m} \begin{bmatrix} e_{m}^- \vspace{2pt}\\ h_{m}^-
    \end{bmatrix}  \textrm{ }\rightarrow  \textrm{ }{\bm{w}^+_{\ell}} = \sum_{m=1}^{N_c} [\mathbf{A}]_{\ell m} {\bm{w}_{m}^-}
    \label{eq:sumcontributions}
\end{equation}
If $\mathbf A=\mathbf A_{\rm loc}$ represents a \emph{single} \emph{local} metasurface operator, all $[\mathbf A]_{\ell m}$ matrices vanish except $[\mathbf A]_{\ell \ell}$, leading to 
\begin{equation}
    \begin{bmatrix}
        e_{\ell}^+ \vspace{2pt}\\ h_{\ell}^+
    \end{bmatrix} =  [\mathbf{A}]_{\ell \ell} \begin{bmatrix} e_{\ell}^- \vspace{2pt} \\ h_{\ell}^-
    \end{bmatrix} \quad \textrm{or} \quad \begin{bmatrix}
        e_{\ell}^- \vspace{2pt}\\ h_{\ell}^-
    \end{bmatrix} =  [\mathbf{A}]_{\ell \ell}^{-1} \begin{bmatrix} e_{\ell}^+ \vspace{2pt}\\ h_{\ell}^+
    \end{bmatrix}.
\label{eq:sumcontributionslocal}
\end{equation}
Note that this also means that for a single local metasurface the inverse of $[\mathbf A]_{\ell \ell}$ is the same as the $ABCD$ two-port representation of the $\ell$th unit cell. Thus, for single local metasurfaces, the determinant of $[\mathbf{A}]_{\ell \ell}$ must be unity due to reciprocity. In contrast, if $\mathbf A=\mathbf A_{\rm nonloc}$ represents a \emph{nonlocal} metasurface operator, $[\mathbf A]_{\ell m}$ will be nonzero for at least some $\ell\neq m$, and the determinant of $[\mathbf{A}]_{\ell \ell}$ is not necessary unity.

\section{Cascaded Local Metasurfaces}
\label{sec:layers}
Throughout this work, the term cascaded metasurfaces refers exclusively to a cascade of \emph{local} metasurfaces. To this end, after discussing the gap between consecutive metasurfaces, we derive a mathematical constraint on the operator associated with a cascade of two local metasurfaces. We then show how a third local metasurface can relax this constraint. 

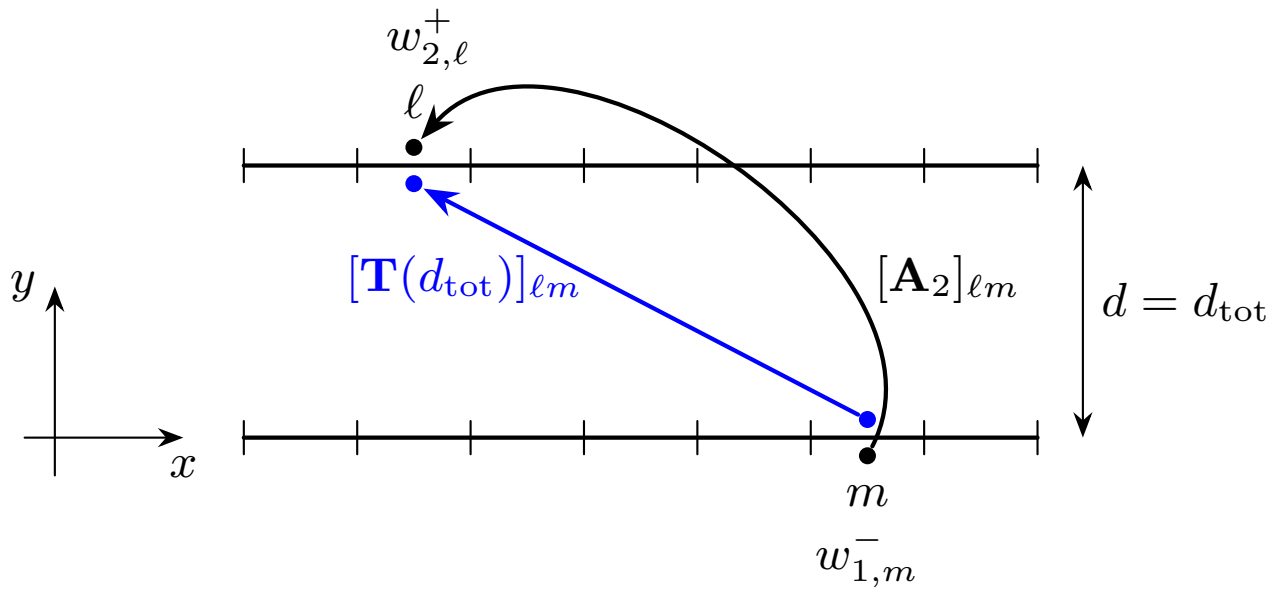
\begin{figure}[t!]
\centering
\begin{tikzpicture}[
    >=Stealth,
    line cap=round,
    every node/.style={font=\small}
]
    \def\surfaceHeight{1.8}
    \def\surfaceLeft{1.25}
    \def\surfaceRight{6.50}

    \draw[->] (-0.20,0) -- (0.85,0) node[below] {$x$};
    \draw[->] (0,-0.25) -- (0,1) node[left] {$y$};

    \foreach \y in {0,\surfaceHeight} {
        \draw[thick] (\surfaceLeft,\y) -- (\surfaceRight,\y);
        \foreach \x in {1.25,2.00,2.75,3.50,4.25,5.00,5.75,6.50} {
            \draw (\x,{\y-0.11}) -- (\x,{\y+0.11});
        }
    }

    \coordinate (inputCell)  at (5.375,-0.12);
\coordinate (outputCell) at (2.375,{\surfaceHeight+0.12});

\coordinate (inputCell2)  at (5.375,+0.12);
\coordinate (outputCell2) at (2.375,{\surfaceHeight-0.12});

     \draw[->,thick,shorten >=2pt,shorten <=2pt]
    (inputCell) to[bend right=83] (outputCell);
    \fill (inputCell) circle (1.6pt);
    \fill (outputCell) circle (1.6pt);
    \fill[blue] (inputCell2) circle (1.6pt);
    \fill[blue] (outputCell2) circle (1.6pt);
    \draw[->,thick,shorten >=2pt,shorten <=2pt,blue]
       (inputCell2) -- (outputCell2);

    \node[below=2pt] at (inputCell) {$m$};
    \node[below=10pt] at (inputCell) {$w_{1,m}^{-}$};
    \node[above=2pt] at (outputCell) {$\ell$};
    \node[above=11pt,xshift=1mm] at (outputCell) {$w_{2,\ell}^{+}$};

    \node[anchor=west,xshift=12mm] at (4.10,1.05)
        {$[\mathbf{A}_2]_{\ell m}$};
        \node[anchor=west,xshift=-23mm,blue] at (4.10,1.05)
        {$[\mathbf{T}(d_{\rm tot})]_{\ell m}$};

    \draw[<->] (6.8,0) -- (6.8,\surfaceHeight)
        node[midway,right] {$d=d_{\rm tot}$};
\end{tikzpicture}
\caption{Cascade of two local metasurfaces: linking the tangential fields on  the input face of the $m$th unit cell of the first metasurface to its contribution to the tangential fields on the output face of the $\ell$th unit cell of the second metasurface is presented by a $2\times 2$ matrix denoted by $[\Acas_{2}]_{\ell m}$. Also, the $2\times 2$ matrix $[\mathbf{T}(d_{\rm tot})]_{\ell m}$ plays a similar role but for the tangential fields on the output face of the $m$th unit cell and the input face of the $\ell$th unit cell.}\label{fig:unitcellmapping}
\end{figure}

\subsection{Gap Propagation Operator}
\label{sec:gap}
Let us first consider the separation (gap) between two consecutive metasurfaces in the cascaded system, which is denoted by the distance $d$ in Fig.~\ref{fig:setup}. Propagation through the gap between two consecutive metasurfaces in a cascaded local metasurface system is evaluated in the spectral domain using the DFT. Each Fourier mode propagates independently over a distance $d$, after which the inverse DFT transforms the fields back to the spatial domain at the next metasurface. The resulting transformation is expressed as
\begin{equation}
    \bm w(y+d)=\Tg(d)\bm w(y),
\label{eq:Tspatial}
\end{equation}
where
\begin{equation}
\Tg(d)=
\begin{bmatrix}
    \Fb^{\mathrm H}&\mathbf 0\\
    \mathbf 0&\Fb^{\mathrm H}
\end{bmatrix}
\Tm(d)
\begin{bmatrix}
    \Fb&\mathbf 0\\
    \mathbf 0&\Fb
\end{bmatrix}.
\label{eq:T_spatial}
\end{equation}
Here, the complex matrix $\Tm(d)\in\mathbb C^{2N_c\times2N_c}$ is the modal propagation operator derived in Appendix~\ref{app:gap}, and $\Tg(d)$ maps the total fields from the lower plane of the gap to the upper plane in the spatial domain. $\Tg(d)$ is generally non-diagonal and therefore couples the fields between different cells. {Additionally, as noted in Appendix~\ref{app:gap}, it also has the property of}  
\begin{equation}
    \Tg(d_1+d_2)=\Tg(d_1)\Tg(d_2).
\label{eq:semigroup}
\end{equation}

\subsection{Operator of a Two-Metasurface Cascade: \texorpdfstring{$\Acas_{2}$}{}}
\label{sec:det2}
For a cascade of two local metasurfaces, the tangential fields on the output aperture (i.e., output face of the second metasurface), denoted by $\bm w^+_2$, are related to the tangential fields on the input face of the cascade (i.e., input face of the first metasurface), denoted by $\bm w^-_1$, through the matrix $\Acas_{2}$ as
\begin{equation}
    \bm w^+_2=\Acas_{2}\bm w^-_1.
    \label{eq:A2general}
\end{equation}
The subscript `$2$' in $\Acas_{2}$ indicates that the cascade consists of `two' local metasurfaces. Applying~(\ref{eq:cayley}) to the first metasurface, propagating the fields across the gap using~(\ref{eq:Tspatial}), and then applying~(\ref{eq:cayley}) to the second metasurface gives
\begin{equation}
    \Acas_{2}=\Cay(\mathbf X^{(2)})\Tg(d_{\rm tot})\Cay(\mathbf X^{(1)}),
\label{eq:A2}
\end{equation}
where $\mathbf X^{(i)}$ is the property matrix of the $i$th local metasurface. We refer to $\Acas_{2}$ as the operator of a two-metasurface cascade or simply as the cascaded metasurface operator when the number of constituent metasurfaces is clear from the context.

\begin{figure}[t!]
\centering
\begin{tikzpicture}[
    >=Stealth,
    line cap=round,
    every node/.style={font=\small}
]
    \def\surfaceLeft{1.25}
    \def\surfaceRight{6.50}

    \draw[->] (-0.20,0) -- (0.85,0) node[below] {$x$};
    \draw[->] (0,-0.25) -- (0,1) node[left] {$y$};

    \draw[thick] (\surfaceLeft,0) -- (\surfaceRight,0);
    \foreach \x in {1.25,2.00,2.75,3.50,4.25,5.00,5.75,6.50} {
        \draw (\x,-0.11) -- (\x,0.11);
    }

    \coordinate (inputCell)  at (5.375,-0.12);
    \coordinate (outputCell) at (2.375,0.12);

    \draw[->,thick,shorten >=2pt,shorten <=2pt]
        (inputCell) to[bend right=75]
        node[midway,above] {$\big[\Cay(\mathbf X_{\textrm{nonloc}})\big]_{\ell m}$}
        (outputCell);

    \fill (inputCell) circle (1.6pt);
    \fill (outputCell) circle (1.6pt);

    \node[below=2pt] at (inputCell) {$m$};
    \node[below=2pt] at (outputCell) {$\ell$};

    \node[below=10pt] at (inputCell) {$w_m^-=w_{1,m}^{-}$};
    \node[above=10pt,xshift=-5mm] at (outputCell) {$w_{\ell}^+=w_{2,\ell}^{+}$};
\end{tikzpicture}
\caption{A single nonlocal metasurface: linking the tangential fields on  the input face of the $m$th unit cell to its contribution to the tangential fields on the output face of the $\ell$th unit cell is presented by a $2\times 2$ matrix denoted by $\big[\Cay(\mathbf X_{\textrm{nonloc}})\big]_{\ell m}$.}\label{fig:unitcellmapping2}
\end{figure}
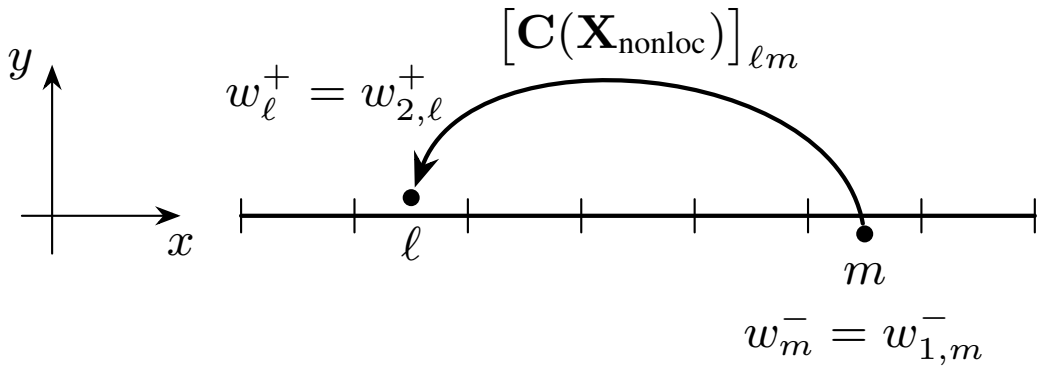

\subsection{Mathematical Constraint on \texorpdfstring{$\Acas_{2}$}{}}
\label{subsec:cons}
Let $\bm w^-_{1,m}$ and $\bm w^+_{2,\ell}$ denote the state vectors at the input face of the $m$th unit cell of the first metasurface and the output face of the $\ell$th unit cell of the second metasurface, respectively, as shown in Fig.~\ref{fig:unitcellmapping}. Thus, based on (\ref{eq:A2general}) and (\ref{eq:sumcontributions}), the state vector $\bm w^+_{2,\ell}$ can be written as
\begin{equation}
    \bm w^+_{2,\ell}=\sum_{m=1}^{N_c}\big[\Acas_{2}\big]_{\ell m}\bm w^-_{1,m},
\label{eq:block_mapping}
\end{equation}
where $[\Acas_{2}]_{\ell m}\in\mathbb C^{2\times2}$ maps the field at the input face of the $m$th unit cell of the first metasurface to its contribution at the output face of the $\ell$th unit cell on the second metasurface.

Since each of the two metasurfaces is local, based on (\ref{eq:A2}), $[\Acas_{2}]_{\ell m}$ can be written as  
\begin{equation}
    [\Acas_{2}]_{\ell m}=
    [\Cay(\mathbf X^{(2)})]_{\ell\ell}
    \big[\Tg(d_{\rm tot})\big]_{\ell m}
    [\Cay(\mathbf X^{(1)})]_{mm},
\label{eq:sandwich}
\end{equation}
where $[\Cay(\mathbf X^{(2)})]_{\ell\ell}$ and $[\Cay(\mathbf X^{(1)})]_{mm}$ are the local $2\!\times\!2$ transfer matrices, equivalent to the \emph{inverse} of the two-port $ABCD$ matrices associated with the $\ell$th unit cell on the second metasurface and the $m$th unit cell on the first metasurface, respectively. (See Appendix~\ref{app:simplification} for more details.) Also, $[\Tg(d_{\rm tot})]_{\ell m}$ describes the propagation contribution from cell $m$ to cell $\ell$ as depicted in Fig.~\ref{fig:unitcellmapping}. 

Taking the determinant of~\eqref{eq:sandwich} gives
\begin{align}
    \det\!&\left(\big[\Acas_{2}\big]_{\ell m}\right)= \nonumber\\
    &\det\!\left([\Cay^{(2)}]_{\ell\ell}\right)
    \det\!\left(\big[\Tg(d_{\rm tot})\big]_{\ell m}\right)
    \det\!\left([\Cay^{(1)}]_{mm}\right),
\end{align}
where $[\Cay^{(2)}]_{\ell\ell}\triangleq[\Cay(\mathbf X^{(2)})]_{\ell\ell}$ and $[\Cay^{(1)}]_{mm}\triangleq[\Cay(\mathbf X^{(1)})]_{mm}$ are used for brevity. As noted in Appendix~\ref{app:simplification}, and as expected from reciprocity, we have
\begin{equation}
    \det\!\left(\big[\Cay^{(2)}\big]_{\ell \ell}\right)=\det\!\left([\Cay^{(1)}]_{mm}\right)=1.
\end{equation}
Therefore,
\begin{equation}
    \det\!\left(\big[\Acas_{2}\big]_{\ell m}\right)=\det\!\left(\big[\Tg(d_{\rm tot})\big]_{\ell m}\right)
    \qquad \forall\,\ell,m.
\label{eq:two_layer_det}
\end{equation}
That is, for a fixed gap and unit cell discretization, the determinant of each cell-to-cell transfer block from the first metasurface to the second one is therefore fixed by the propagation operator and \emph{cannot} be changed by the properties of the two local metasurfaces. This is the main constraint that we utilize to establish that a cascade of two local metasurfaces cannot emulate an arbitrary nonlocal operator.

\subsection{Two-Metasurface Cascade cannot Realize Arbitrary Nonlocal Operators}
Let us consider an equivalent single nonlocal metasurface with the property matrix $\mathbf X_{\textrm{nonloc}}$. Since it is equivalent to our cascade of two local metasurfaces, it needs to be able to transform $\bm w_1^-$ to $\bm w_2^+$; thus, we can use (\ref{eq:cayley}) to write 
\begin{equation}
    \bm w^+_2=\Cay(\mathbf X_{\textrm{nonloc}})\bm w^-_1.
\label{eq:marioEq}
\end{equation}
Based on~\eqref{eq:sumcontributions}, the above expression can also be written as
\begin{equation}
    \bm w^+_{2,\ell}=\sum_{m=1}^{N_c}\big[\Cay(\mathbf X_{\textrm{nonloc}})\big]_{\ell m}\bm w^-_{1,m},
\label{eq:nonlocal_block_mapping}
\end{equation}
where $\big[\Cay(\mathbf X_{\textrm{nonloc}})\big]_{\ell m}$ maps the fields at the input face cell of the $m$th unit cell to its contribution to the fields at output face of the $\ell$th unit cell as shown in Fig.~\ref{fig:unitcellmapping2}. To reproduce the two-metasurface cascade for any arbitrary input field, we must satisfy
\begin{equation}
    \big[\Cay(\mathbf X_{\textrm{nonloc}})\big]_{\ell m}
    =
    \big[\Acas_2\big]_{\ell m},
    \qquad \forall\,\ell,m.
\end{equation}
Based on~\eqref{eq:two_layer_det}, any nonlocal operator realizable by the cascade of two local metasurfaces  must satisfy
\begin{equation}
    \det\!\left(\big[\Cay(\mathbf X_{\textrm{nonloc}})\big]_{\ell m}\right)=\det\!\left(\big[\Tg(d_{\rm tot})\big]_{\ell m}\right),
    \quad \forall\,\ell,m.
\label{eq:nonlocal_two_layer_condition}
\end{equation}
Hence, in the reverse mapping, if a desired nonlocal operator violates~\eqref{eq:nonlocal_two_layer_condition} for any unit cell pair, it cannot be realized by two local metasurfaces with a predefined separation. This result establishes the first contribution listed in Section~\ref{sec:intro}.
\begin{figure}[t!]
\centering
\begin{tikzpicture}[
    >=Stealth,
    line cap=round,
    every node/.style={font=\small}
]
    \def\surfaceHeight{1.8}
    \def\surfaceLeft{1.25}
    \def\surfaceRight{6.50}

    \draw[->] (-0.20,0) -- (0.85,0) node[below] {$x$};
    \draw[->] (0,-0.25) -- (0,1) node[left] {$y$};

    \foreach \y in {0,\surfaceHeight,2*\surfaceHeight} {
        \draw[thick] (\surfaceLeft,\y) -- (\surfaceRight,\y);
        \foreach \x in {1.25,2.00,2.75,3.50,4.25,5.00,5.75,6.50} {
            \draw (\x,{\y-0.11}) -- (\x,{\y+0.11});
        }
    }

    \coordinate (inputCell) at (5.375,-0.12);
    \coordinate (outputCell) at (2.375,{2*\surfaceHeight+0.12});

    \coordinate (inputCell2) at (5.375,0.12);
    \coordinate (middleCellMinus) at (3.875,{\surfaceHeight-0.12});
    \coordinate (middleCellPlus) at (3.875,{\surfaceHeight+0.12});
    \coordinate (outputCell2) at (2.375,{2*\surfaceHeight-0.12});

    \draw[->,thick,shorten >=2pt,shorten <=2pt]
        (inputCell) to[bend right=83] (outputCell);

    \draw[->,thick,blue,shorten >=2pt,shorten <=2pt]
        (inputCell2) -- (middleCellMinus);

    \draw[->,thick,red,shorten >=2pt,shorten <=2pt]
        (middleCellPlus) -- (outputCell2);

    \fill (inputCell) circle (1.6pt);
    \fill (outputCell) circle (1.6pt);

    \fill[blue] (inputCell2) circle (1.6pt);
    \fill[blue] (middleCellMinus) circle (1.6pt);
    \fill[red] (middleCellPlus) circle (1.6pt);
    \fill[red] (outputCell2) circle (1.6pt);

    \node[below=2pt] at (inputCell) {$m$};
    \node[below left=2pt] at (middleCellMinus) {$k$};
    \node[above=2pt] at (outputCell) {$\ell$};

    \draw[<->] (6.8,0) -- (6.8,\surfaceHeight)
        node[midway,right] {$\dfrac{d_{\rm tot}}{2}$};

    \draw[<->] (6.8,\surfaceHeight) -- (6.8,{2*\surfaceHeight})
        node[midway,right] {$\dfrac{d_{\rm tot}}{2}$};

\node[anchor=west,xshift=12mm] at (3.6,3.05)
        {$[\mathbf{A}_3]_{\ell m}$};
        \node[anchor=west,xshift=-23mm,blue] at (5.6,.8)
        {$[\mathbf{T}_{1/2}]_{km}$};
         \node[anchor=west,xshift=-23mm,red] at (3.8,2.8)
        {$[\mathbf{T}_{1/2}]_{\ell k}$};
\node[below=10pt] at (inputCell) {$w_{1,m}^{-}$};
\node[above=10pt] at (outputCell) {$w_{3,\ell}^{+}$};

\end{tikzpicture}
\caption{Cascade of three local metasurfaces. The three $2\times 2$ matrices, denoted by $[\mathbf{A}_3]_{\ell m}$, $[\mathbf{T}_{1/2}]_{km}$, and $[\mathbf{T}_{1/2}]_{\ell k}$, are defined similar to Fig.~\ref{fig:unitcellmapping}.}\label{fig:unitcellmapping3}
\end{figure}
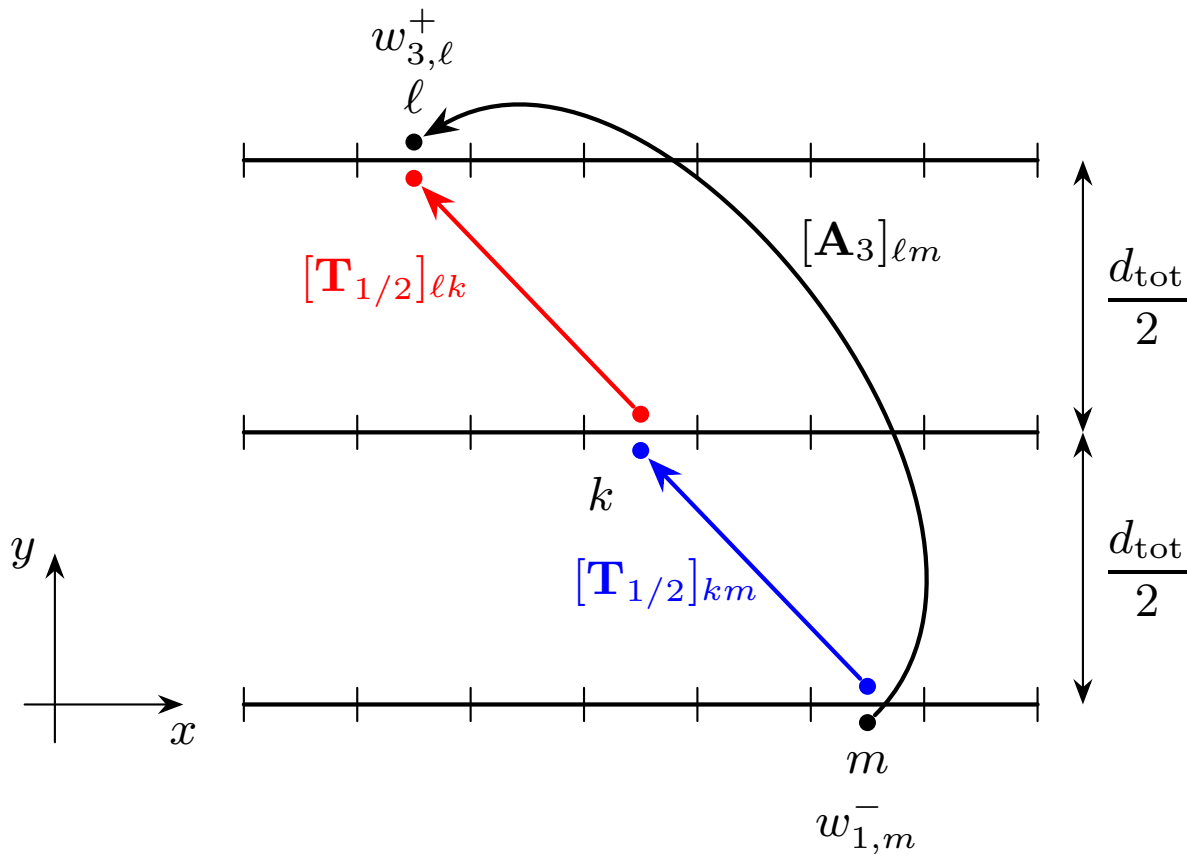

\subsection{Operator of a Three-Metasurface Cascade: \texorpdfstring{$\Acas_{3}$}{}}
Consider Fig.~\ref{fig:unitcellmapping3} that depicts three equally spaced local metasurfaces over the same total separation $d_{\rm tot}$, and define
$\Tg_{1/2}=\Tg(d_{\rm tot}/2)$. The three-metasurface cascade operator is then given by
\begin{equation}
\Acas_{3}=\Cay(\mathbf X^{(3)})\Tg_{1/2}\Cay(\mathbf X^{(2)})\Tg_{1/2}\Cay(\mathbf X^{(1)}).
\label{eq:A3}
\end{equation}

\subsection{Three-Metasurface Cascades Enable Nonlocal Operators Beyond the Capabilities of Two-Metasurface Cascades}
\label{sec:strict}
Let $\mathcal A_2$ and $\mathcal A_3$ denote the sets of
operators attainable by cascades of two and three nontrivial
local metasurfaces, respectively, with the same discretization
and total separation $d_{\rm tot}$. Setting $\Cay(\mathbf X^{(2)})=\Id$ in~\eqref{eq:A3} and noting that $\Tg_{1/2}^2=\Tg(d_{\rm tot})$ based on~\eqref{eq:semigroup}, we can conclude that the three-metasurface cascade operator in (\ref{eq:A3}) recovers the two-metasurface
cascade operator in~\eqref{eq:A2}. However, the assumption of $\Cay(\mathbf X^{(2)})=\Id$ requires $\mathbf X^{(2)}=\mathbf 0$, which corresponds to
removing the middle metasurface.\footnote{Note that we can obtain a transparent middle metasurface with a prescribed transmission phase shift for a specific illumination condition; however, our argument above requires transparency for arbitrary illumination  from both sides. Therefore, such fixed-illumination transparent designs are not applicable here. Recently, transparent metasurfaces for arbitrary illumination have been developed by employing normal surface susceptibilities~\cite{epstein2024radome,epstein2024aom,MarioEuCAP2025}; however, these designs are beyond the scope of our work since our utilized GSTCs are solely based on tangential surface susceptibilities.} Therefore, this cannot be regarded as a proof of $\mathcal{A}_2\subseteq \mathcal{A}_3$ where $\subseteq$ denotes set inclusion. 

Nevertheless, it can be shown that every metasurface cascade operator within $\mathcal{A}_2$ can be approximated arbitrarily closely with a metasurface cascade operator in $\mathcal{A}_3$. This approximation is with respect to the Frobenius norm of the matrix which means that $\norm{\mathbf{A}_2-\mathbf{A}_3}_{F}$ can be made arbitrarily small. To this end, consider any two-metasurface cascade in $\mathcal A_2$ and keep its two metasurfaces fixed as the outer metasurfaces in our three-metasurface cascade, i.e., as $\mathbf X^{(1)}$ and $\mathbf X^{(3)}$. For the middle metasurface $\mathbf X^{(2)}$, based on~\eqref{eq:blocks}, we use
\begin{equation}
\mathbf X^{(2)}=
\begin{bmatrix}
    \mathbf 0&j\epsilon\Id\\
    j\epsilon\Id&\mathbf 0
\end{bmatrix}, \qquad \epsilon \in \mathbb{R} \setminus \{0\},
\end{equation}
which represents a nontrivial, reciprocal, and lossless local metasurface. As $\epsilon$ approaches zero, $\mathbf X^{(2)}\to\mathbf 0$, and thus $\Cay(\mathbf X^{(2)})\to\Id$ by~\eqref{eq:cayley}. Thus, the resulting three-metasurface cascade operator approaches the given two-metasurface cascade operator arbitrarily closely. Since every operator in $\mathcal A_2$ can be approximated arbitrarily closely by operators in $\mathcal A_3$, we obtain $\overline{\mathcal A_2}\subseteq\overline{\mathcal A_3}$, where the overline denotes the closure with respect to the Frobenius norm. (The closure of $\mathcal{A}_3$, denoted by $\overline{\mathcal A_3}$ consists of $\mathcal{A}_3$ itself and all the operators its members can approximate arbitrarily closely.)

Next, we present why three-metasurface cascades are \emph{not} subject to the constraint (\ref{eq:two_layer_det}) associated with two-metasurface cascades. Applying the notation in Section~\ref{subsec:matrixnotation} to~\eqref{eq:A3} and noting  Fig.~\ref{fig:unitcellmapping3}, we have
\begin{align}
&\big[\Acas_{3}\big]_{\ell m}= \nonumber \\&
[\mathbf C^{(3)}]_{\ell\ell}
\left[\sum_{k=1}^{N_c}\big[\Tg_{1/2}\big]_{\ell k}[\mathbf C^{(2)}]_{kk}\big[\Tg_{1/2}\big]_{km}\right]
[\mathbf C^{(1)}]_{mm},
\label{eq:three_layer_sum}
\end{align}
where $\mathbf C^{(i)} = \mathbf C(\mathbf X^{(i)})$ and $k$ indexes the unit cells of the middle metasurface. To separate the contribution of the middle metasurface, we use the identity matrix $\Id$ and write
\begin{equation}
    [\mathbf C^{(2)}]_{kk}=\Id+\big([\mathbf C^{(2)}]_{kk}-\Id\big).
\label{eq:Cmiddle_delta}
\end{equation}
Substituting~\eqref{eq:Cmiddle_delta} into~\eqref{eq:three_layer_sum} gives
\begin{align}
    &\big[\Acas_{3}\big]_{\ell m}
    =[\mathbf C^{(3)}]_{\ell\ell}
    \big[\Tg(d_{\rm tot})]_{\ell m}
    [\mathbf C^{(1)}]_{mm} + \nonumber\\
    &[\mathbf C^{(3)}]_{\ell\ell}
    \left[
    \sum_{k=1}^{N_c}
    \big[\Tg_{1/2}\big]_{\ell k}
    \big([\mathbf C^{(2)}]_{kk}-\Id\big)
    \big[\Tg_{1/2}\big]_{km}
    \right][\mathbf C^{(1)}]_{mm}.
\label{eq:three_layer_decomp}
\end{align}
The first term on the right hand side has the same form as the two-metasurface operator in~\eqref{eq:sandwich}. The second term on the right hand side is introduced by the middle metasurface and provides an additional cell-to-cell coupling term. Therefore, it is expected that three-metasurface cascades are not bound by the two-metasurface determinant constraint (\ref{eq:two_layer_det}).

To prove this rigorously, Appendix~\ref{app:example} constructs an explicit cascade of three nontrivial local metasurfaces whose operator violates the determinant constraint \eqref{eq:two_layer_det}. Since the determinant is continuous, every operator in $\overline{\mathcal A_2}$ satisfies \eqref{eq:two_layer_det}. Hence, the constructed operator belongs to $\mathcal A_3$ but not to $\overline{\mathcal A_2}$. Combining this result with $\overline{\mathcal A_2}\subseteq\overline{\mathcal A_3}$ shown above gives, under the assumptions of Appendix~\ref{app:example}, we arrive at $\overline{\mathcal A_2}\subsetneq \overline{\mathcal A_3}$. The symbol `$\subsetneq$' denotes the proper subset (strict inclusion); i.e., $\overline{\mathcal A_2}\subseteq \overline{\mathcal A_3}$ \emph{and} $\overline{\mathcal A_2}\neq\overline{\mathcal A_3}$. Thus, three-metasurface cascades can realize nonlocal operators that cannot be approximated arbitrarily closely by two-metasurface cascades. This establishes the second contribution listed in Section~\ref{sec:intro}.

\section{Reverse Mapping: Synthesis Problem}
\label{sec:synth}
This section establishes the third contribution of this paper outlined in Section~\ref{sec:intro}, which is concerned with the reverse mapping problem. That is, it aims to synthesize desired nonlocal operators using cascaded local metasurfaces.  
\begin{figure*}[t!]
\centering
\includegraphics[width=1.0\textwidth]{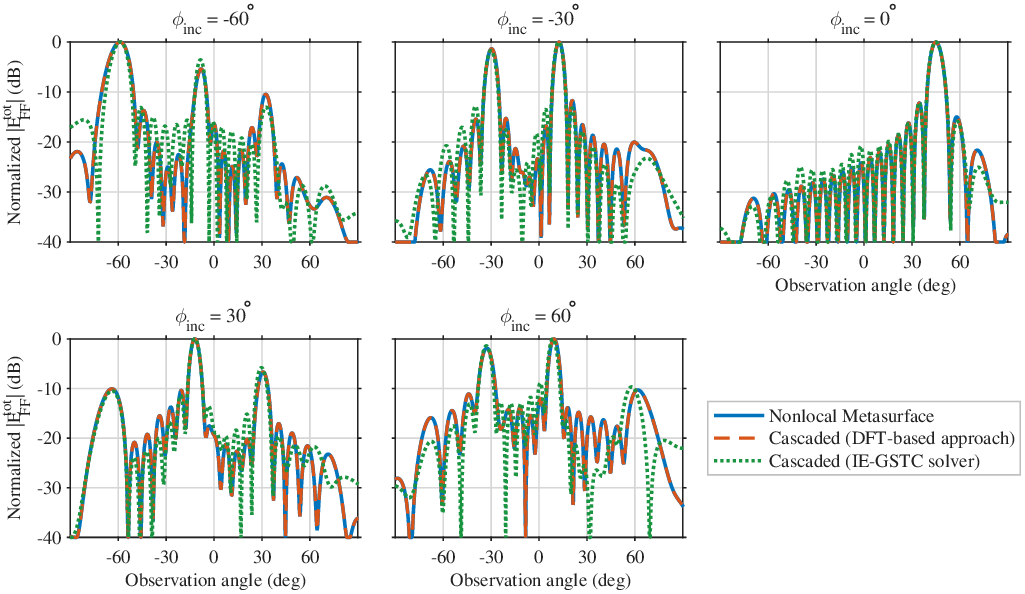}
\caption{Normalized transmitted far-field patterns $|E_{\rm FF}^{\rm tot}|$ for Example~I ($M=2$). The far-field patterns of the nonlocal metasurface are compared with those of the cascaded metasurface system under different plane-wave incidence angles $\phi_{\rm inc}$. The incidence angle is measured from the metasurface normal ($+\hat{y}$), with positive angles toward $+\hat{x}$.}
\label{fig:comparison_ex1}
\end{figure*}

\subsection{Known Quantity: Nonlocal Property Matrix}
In the reverse mapping problem, the known quantity is the property matrix $\mathbf X_{\textrm{nonloc}}$ of the desired hypothetical nonlocal metasurface. Note that when we have $\mathbf X_{\textrm{nonloc}}$, we can also obtain the desired nonlocal operator $\mathbf{A}_{\textrm{nonloc}}=\Cay(\mathbf X_{\textrm{nonloc}})$ using (\ref{eq:cayley}).
\subsection{Unknown Quantities: Local Property Matrices}
Given knowledge of the desired nonlocal operator $\mathbf{A}_{\textrm{nonloc}}=\Cay(\mathbf X_{\textrm{nonloc}})$, we aim to determine the properties of $M$ local metasurfaces arranged parallel to one another with a uniform spacing of $d$ shown in Fig.~\ref{fig:setup}, such that their cascade realizes the desired nonlocal operator. Therefore, the unknown quantities are the local property matrices of these $M$ constituent local metasurfaces denoted by $\mathbf X^{(1)}$ to $\mathbf X^{(M)}$.

\subsection{Formation of the Unknown Vector}
To facilitate the optimization, we collect the independent real parameters of the unknown local property matrices $\mathbf X^{(1)}$ to $\mathbf X^{(M)}$ into a single unknown vector. Since each local metasurface satisfies the reciprocity and losslessness conditions, based on~(\ref{eq:blocks})-\eqref{eq:lossless_reciproal}, the property matrix of the $m$th local metasurface can be written as
\begin{align}
\mathbf X^{(m)}&=
\begin{bmatrix}
    \mathbf G^{(m)}&j\mathbf U^{(m)}\\
    j\mathbf V^{(m)}&-\mathbf G^{{(m)}^{\mathrm T}}
\end{bmatrix} \xrightarrow{\textrm{locality}}\nonumber \\ &\mathbf X^{(m)}=\begin{bmatrix}
    \operatorname{diag}(\bm g^{(m)}) & j\operatorname{diag}(\bm u^{(m)})\\
    j\operatorname{diag}(\bm v^{(m)}) & -\operatorname{diag}(\bm g^{(m)})
\end{bmatrix},
\label{eq:blocks2}
\end{align}
where `$\operatorname{diag}$' is the diagonal matrix construction operator. This operator takes three real-valued vectors $\bm g^{(m)}$, $\bm u^{(m)}$, and $\bm v^{(m)}$ (all three in $\mathbb{R}^{N_c}$), which are associated with surface susceptibilities of each unit cell, and converts them to diagonal matrices. The design parameters of the $m$th metasurface can then be concatenated into the following vector
\begin{equation}
    \bm\theta^{(m)}=
    \begin{bmatrix}
        \bm g^{(m)}\\
        \bm u^{(m)}\\
        \bm v^{(m)}
    \end{bmatrix}
    \in\mathbb R^{3N_c}.
\end{equation}
The unknown vector in our reverse mapping problem is then
\begin{equation}
    \bm\theta=
    \begin{bmatrix}
        \bm\theta^{(1)}\\
        \vdots\\
        \bm\theta^{(M)}
    \end{bmatrix}
    \in\mathbb R^{3MN_c}.
\label{eq:thetavec}
\end{equation}

\subsection{General Cascade and Estimated Number of Layers}
\label{sec:Mbound}
Now that we have defined the known and unknown quantities for the reverse mapping problem. Let us consider the operator associated with the cascade of $M$ local metasurfaces, as seen in Fig.~\ref{fig:setup}. To this end, we generalize (\ref{eq:A2}), and obtain this operator as
\begin{equation}
    \Acas(\bm\theta;M)=\Cay(\mathbf X^{(M)})\Tg_{M-1}\Cay(\mathbf X^{(M-1)})\cdots\Tg_1\Cay(\mathbf X^{(1)}),
\label{eq:acas}
\end{equation}
where $\Tg_m$ maps the fields across the gap between metasurfaces $m$ and $m+1$. For equal layer spacing, $\Tg_m=\Tg(d)$, with $d=d_{\rm tot}/(M-1)$. 

A dimension-based estimate of the required number of layers follows by comparing the $3MN_c$ real design parameters with the $2N_c^2+N_c$ independent real parameters of a reciprocal and lossless nonlocal operator. Representing a general operator requires the number of surface parameters to satisfy
\begin{equation}
    3MN_c\geq 2N_c^2+N_c,
\label{eq:count}
\end{equation}
which gives
\begin{equation}
    M_{\rm est}=\left\lceil\frac{2N_c+1}{3}\right\rceil.
\label{eq:Mbound}
\end{equation}
Here, $M_{\rm est}$ provides an estimate rather than a strict requirement for every target. As will be seen, an acceptable approximation may be obtained with much fewer layers. 

\subsection{Optimization and Error Metric}
\label{subsec:Opt_error}
For a given $M$, the normalized operator mismatch is defined as
\begin{equation}
    \mathbf E_{\rm op}(\bm\theta;M)=
    \frac{\Acas(\bm\theta;M)-\mathbf{A}_{\textrm{nonloc}}}
    {\norm{\mathbf{A}_{\textrm{nonloc}}}_F},
\label{eq:mismatch}
\end{equation}
where $\norm{\cdot}_F$ denotes the Frobenius norm. To formulate the synthesis as a least-squares problem, the real ($\operatorname{Re}$) and imaginary ($\operatorname{Im}$) parts of the mismatch are stacked into a real-valued residual vector
\begin{equation}
    \bm r(\bm\theta;M)=
    \begin{bmatrix}
        \operatorname{vec}\!\left(
        \operatorname{Re}\{\mathbf E_{\rm op}\}
        \right)\\
        \operatorname{vec}\!\left(
        \operatorname{Im}\{\mathbf E_{\rm op}\}
        \right)
    \end{bmatrix},
\label{eq:residual}
\end{equation}
where $\operatorname{vec}(\cdot)$ denotes column-wise vectorization. The synthesis problem is then formulated as the following minimization to reconstruct an appropriate $\bm\theta$
\begin{equation}
    \bm\theta_{\textrm{recons}} = \arg\min_{\bm\theta}\epsilon_{\rm op}^2(\bm\theta;M)
    =\arg\min_{\bm\theta}\norm{\bm r(\bm\theta;M)}_2^2.
\label{eq:nlls}
\end{equation} 
Here $\epsilon_{\rm op}$ denotes the relative operator error. The problem is solved using the MATLAB function \texttt{lsqnonlin} with the analytical Jacobian given in Appendix~\ref{app:jacobian}. Starting from $M=2$, the number of layers is increased until the relative operator error satisfies $\epsilon_{\rm op}<\epsilon_{\rm th}$. Multiple random initializations are used for each $M$, and the solution with the smallest residual is recorded.  Once $\bm\theta_{\textrm{recons}}$ is obtained, the property matrix of all local metasurfaces can be obtained. We can then use the procedure outlined in Appendix~\ref{app:scattering}, referred to as the DFT-based approach, to find the scattering response of the cascaded metasurface system and compare it with that of the nonlocal metasurface. To further validate the results using an independent metasurface solver, we also employ the IE-GSTC solver~\cite{MarioOJAP2025} which simulates the finite aperture of the metasurface without assuming any periodicity.
\begin{table}[t!]
\caption{Transmitted power fractions for Example~I 
($M=2$) under different plane-wave 
incidence angles.}
\label{tab:transmission_ex1}
\centering
\begin{tabular}{@{}cccc@{}}
\toprule
\multirow{2}{*}{$\phi_{\rm inc}$} &
\multirow{2}{*}{Nonlocal (\%)} &
\multicolumn{2}{c}{Cascaded (\%)} \\
\cmidrule(lr){3-4}
& & DFT-Based Approach & IE-GSTC Solver\\
\midrule
$-60^\circ$ & 24.99 & 24.99 & 23.06\\
$-30^\circ$ & 75.40 & 75.40 & 62.41\\
$0^\circ$   & 97.76 & 97.76 & 98.14\\
$+30^\circ$  & 45.40 & 45.40 & 52.35\\
$+60^\circ$  & 34.79 & 34.79 & 42.65\\
\bottomrule
\end{tabular}
\end{table}

\begin{figure}[t]
\centering
\includegraphics[width=0.86\columnwidth]{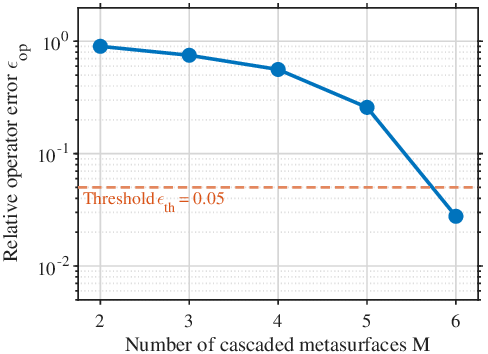}
\caption{Relative operator error as a function of the number of cascaded metasurfaces from $M=2$ to $M=6$ for Example~II. The optimization stops at $M=6$ when $\epsilon_{\rm op}$ falls below the prescribed threshold $\epsilon_{\rm th}=0.05$.}
\label{fig:err}
\end{figure}

\begin{figure*}[t]
\centering
\includegraphics[width=1.0\textwidth]{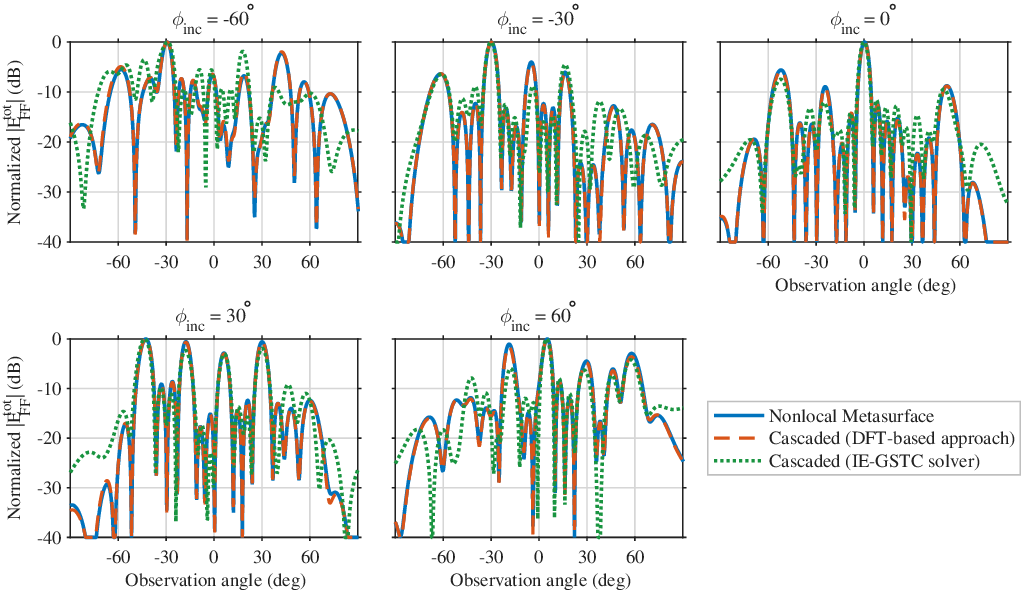}
\caption{Normalized transmitted far-field patterns $|E_{\rm FF}^{\rm tot}|$ for Example~II ($M=6$). The far-field patterns of the nonlocal metasurface are compared with those of the cascaded metasurface system under different plane-wave incidence angles $\phi_{\rm inc}$. The incidence angle is measured from the metasurface normal ($+\hat{y}$), with positive angles toward $+\hat{x}$.}
\label{fig:comparison_ex2}
\end{figure*}

\section{Numerical Results}
\label{sec:num}
Each metasurface consists of $N_c=101$ cells with a unit cell size of $\Delta x=\lambda_0/10$ at $10$~GHz, where $\lambda_0$ is the free-space wavelength. The resulting aperture length is $L=N_c\Delta x=10.1\lambda_0$. The total cascade separation is fixed at $d_{\rm tot}=0.5\lambda_0$, and the $M$ local metasurfaces are equally spaced.
\begin{table}[t]
\caption{Transmitted power fractions for Example~II 
($M=6$) under different plane-wave 
incidence angles.}
\label{tab:transmission_ex2}
\centering
\begin{tabular}{@{}cccc@{}}
\toprule
\multirow{2}{*}{$\phi_{\rm inc}$} &
\multirow{2}{*}{Nonlocal (\%)} &
\multicolumn{2}{c}{Cascaded (\%)} \\
\cmidrule(lr){3-4}
& & DFT-Based Approach & IE-GSTC Solver \\
\midrule
$-60^\circ$ & 24.14 & 24.60 & 18.78\\
$-30^\circ$ & 49.45 & 48.32 & 39.12\\
$0^\circ$   & 37.77 & 35.80 & 41.02\\
$+30^\circ$  & 45.31 & 45.92 & 42.98\\
$+60^\circ$  & 16.87 & 16.08 & 12.81\\
\bottomrule
\end{tabular}
\end{table}

\subsection{Example I}
The key feature of the first example is that the desired nonlocal operator $\mathbf{A}_{\textrm{nonloc}}$ is intentionally generated from a known two-metasurface cascade. This ensures that the desired nonlocal operator is attainable using a cascade of two local metasurfaces. However, in the reverse mapping problem, the properties of these two local metasurfaces are treated as unknowns and must be determined solely from the desired nonlocal operator.

To this end, we first design a two-metasurface cascade using~\cite{Ataloglou2020Design,Gohel2022Conjugate} to redirect a normally incident plane wave to $45^\circ$ with a total separation of $d_{\rm tot}=0.5\lambda_0$ and a near 100\% transmission efficiency.\footnote{Although this particular field transformation can be realized without a cascade, it is used here only to construct a desired nonlocal operator. The subsequent operator synthesis is independent of this specific excitation and is required to reproduce the same scattering response for arbitrary incident fields.} Once the cascaded system is designed, the corresponding cascade operator $\Acas_2$ is calculated from~\eqref{eq:A2} and then used as the desired nonlocal operator $\mathbf A_{\textrm{nonloc}}$. The equivalent nonlocal property matrix $\mathbf X_{\textrm{nonloc}}$ is obtained from~\eqref{eq:Xrecovery}. Since this target operator is generated from a two-metasurface cascade, it is attainable with $M=2$ and satisfies the two-metasurface determinant condition. The synthesis is then performed based on the knowledge of $\mathbf A_{\textrm{nonloc}}$ and assuming $M\!=\!2$, \emph{without} requiring the knowledge of the original local surface parameters. Solving~\eqref{eq:nlls} using \texttt{lsqnonlin} yields a value of $5.90\times10^{-14}$ for $\epsilon_{\rm op}(\theta_{\textrm{recons}};2)$, confirming that the target operator is recovered to numerical precision.

With known $\theta_{\textrm{recons}}$, we can now construct our cascaded local metasurface system and compare its scattering performance with that of the nonlocal metasurface. For true equivalence, we need to show that these two different systems exhibit identical scattering performance under any incident fields. To this end, plane waves with $\phi_{\rm inc}=\pm60^\circ,\pm30^\circ,0^\circ$ are considered. ($0^{\circ}$ means normally incident plane wave.) These plane waves are used only for validation, while the synthesized operator remains applicable to arbitrary incident fields. 

For each incidence angle, the reflected and transmitted fields are calculated from~\eqref{eq:scattering_solution} in Appendix~\ref{app:scattering}. The transmitted far-field patterns are then calculated from the output-plane tangential fields using the two-dimensional free-space Green's function~\cite{Pearson2022Optimization}. For independent validation, the synthesized local surface susceptibilities are also evaluated using the IE-GSTC solver~\cite{MarioOJAP2025}. Fig.~\ref{fig:comparison_ex1} and Table~\ref{tab:transmission_ex1} present the transmitted far-field patterns and power fractions for Example~I, respectively. Fig.~\ref{fig:comparison_ex1} shows that the resulting far-field patterns of the cascaded metasurface system and those of the nonlocal metasurface are very close for all representative incidence angles. Table~\ref{tab:transmission_ex1} shows the achieved transmission efficiencies of the nonlocal metasurface and the cascaded metasurface system are similar for all representative incidence angles.\footnote{Note that since the metasurfaces are lossless and passive, any reduction in transmitted power is mainly associated with the reflection into the half-space on the incident side of the metasurface system.} At an incidence angle of $0^\circ$, the results in Fig.~\ref{fig:comparison_ex1} and Table~\ref{tab:transmission_ex1} indicate a transmitted beam at $45^\circ$ with close to $100\%$ transmission efficiency. This is expected because the desired nonlocal operator was generated from a two-metasurface cascade designed to achieve nearly $100\%$ transmission efficiency for this particular incidence angle. The IE-GSTC results show transmission trends similar to those of the DFT-based model for the other incidence angles.

\subsection{Example II}
In contrast to Example~I where we knew that the synthesis of the nonlocal operator is possible using a cascade of two local metasurfaces, Example~II considers a generic desired reciprocal, lossless, and passive nonlocal operator. Therefore, we do not know \textit{a priori} how many local metasurfaces are required. That is why the optimization in Example~II starts with two local metasurfaces ($M=2$) and then progressively increases $M$ until convergence is achieved. (Convergence requires $\epsilon_{\rm op}<\epsilon_{\rm th}=0.05$.)  Similar to Example~I, the total separation remains at $d_{\rm tot}=0.5\lambda_0$ and the aperture length remains at $L=10.1\lambda_0$. Multiple $\bm \theta$ initializations are used for each $M$, and the solution with the smallest error is retained. 

As shown in Fig.~\ref{fig:err}, $\epsilon_{\rm op}$ decreases from $9.01\times10^{-1}$ at $M=2$ to $2.77\times10^{-2}$ at $M=6$. Therefore, the prescribed threshold is reached at $M=6$, well below the dimension-based estimate in (\ref{eq:Mbound}). The required number of layers depends on the desired nonlocal operator and $M_{\rm est}$, therefore provides an estimate for representing a general nonlocal operator rather than a strict requirement for a given nonlocal operator. The obtained errors also depend on the initialization and numerical optimization and therefore do not necessarily represent the minimum achievable error for each $M$.

Using the same five plane-wave excitations in Example~I, Fig.~\ref{fig:comparison_ex2} and Table~\ref{tab:transmission_ex2} compare the transmitted far-field patterns and transmitted power fractions  for Example~II, respectively. The far-field patterns of the synthesized six-metasurface cascade agree with those of the desired nonlocal operator for all five incidence angles, with the maximum difference in transmitted power being $1.97\%$. The IE-GSTC results also show similar side lobes. However, the differences occur since the periodic DFT model does not fully capture the finite-aperture effects in the IE-GSTC model. The differences are most significant at $\phi_{\rm inc}=\pm60^\circ$. As shown in Table~\ref{tab:transmission_ex2}, the transmitted power is relatively lower at these angles, making aperture truncation and edge scattering effects more significant.

\section{Conclusion}
\label{sec:conclusion}
This paper presented a method to synthesize desired hypothetical nonlocal metasurfaces using a cascade of local metasurfaces. This was performed under the 2D TE assumption for reciprocal, lossless and passive metasurfaces. Instead of focusing on a specific field transformation, we considered operator synthesis. Thus, the desired hypothetical nonlocal metasurface and the obtained cascade of local metasurfaces should have the same scattering response under arbitrary incident fields. To this end, an optimization problem was formulated to minimize the discrepancy between the desired nonlocal operator and the operator associated with a cascade of local metasurfaces. The result of this optimization will then yield the surface properties of each of the local metasurfaces in the cascade. Since the required number of local metasurfaces is not known \textit{a priori}, we solve the optimization problem by progressively increasing the number of constituent local metasurfaces until the convergence is achieved.

\appendices
\section{Properties of the Discrete Fourier Transform}
\label{app:dft}
For the sake of completeness, this appendix reviews some properties of the DFT matrix defined in~\eqref{eq:dft}. For the Fourier mode indices $n$ and $r$ defined in~\eqref{eq:kx_grid},
\begin{equation}
    \big[\Fb\Fb^{\mathrm H}\big](n,r)=\frac{e^{-j(k_{x,n}-k_{x,r})x_{0}}}{N_c}\sum_{p=0}^{N_c-1}e^{-j2\pi(n-r)p/N_c}.
\label{eq:dft_row_product}
\end{equation}
For $n=r$, each term in the summation equals one, so the summation equals $N_c$ and the corresponding diagonal entry is one. When $n\neq r$, define $q=e^{-j2\pi(n-r)/N_c}$. The summation in~\eqref{eq:dft_row_product} is then
\begin{equation}
    \sum_{p=0}^{N_c-1}q^p=\frac{1-q^{N_c}}{1-q}=\frac{1-e^{-j2\pi(n-r)}}{1-q}=0.
\end{equation}
Hence, the diagonal entries of $\Fb\Fb^{\mathrm H}$ are one and all off-diagonal entries are zero, giving
\begin{equation}
    \Fb\Fb^{\mathrm H}=\Id \quad \Rightarrow \quad 
    \Fb^{-1}=\Fb^{\mathrm H}.
\label{eq:dft_unitarity}
\end{equation}
This confirms that $\Fb$ is unitary. The spatial fields are then recovered as
\begin{equation}
    \bm e=\Fb^{\mathrm H}\widetilde{\bm e}\quad ,\quad
    \bm h=\Fb^{\mathrm H}\widetilde{\bm h}.
\label{eq:dft_inverse}
\end{equation}

The unitarity of $\Fb$ also preserves the Euclidean norm,
\begin{equation}
    \norm{\widetilde{\bm e}}_2^2
    =\bm e^{\mathrm H}\Fb^{\mathrm H}\Fb\bm e
    =\norm{\bm e}_2^2,
\label{eq:dft_norm}
\end{equation}
with the same property holding for the magnetic field. Since both fields use the same unitary transformation, their real-power is preserved as
\begin{equation}
    \frac{\Delta x}{2\eta_0}\operatorname{Re}\left\{
    \widetilde{\bm e}^{\mathrm H}\widetilde{\bm h}\right\}
    =\frac{\Delta x}{2\eta_0}\operatorname{Re}\left\{\bm e^{\mathrm H}\bm h\right\}.
\label{eq:dft_power}
\end{equation}
Thus, the unitary DFT preserves the total normal real power
between the spatial and spectral domains without introducing
additional scaling.

\section{DFT-Based Assumption}
\label{app:kx0}
Equation~(\ref{eq:dft}) is implemented using the transverse wavenumber $k_{x,n}=2\pi n/L$ in (\ref{eq:kx_grid}), which assumes that the fields have a periodicity of $L$. However, for a single plane wave incident at an angle $\phi_{\rm inc}$, the corresponding transverse wavenumber shifts to
\begin{equation}
    k_{x,n}=k_{x,\rm inc}+\frac{2\pi n}{L},
\label{eq:kx_floquet}
\end{equation}
where the incident transverse wavenumber is $k_{x,\rm inc}=k_0\sin\phi_{\rm inc}$. Subsequently, across one period, each mode has the phase factor
\begin{equation}
    e^{-jk_{x,n}L}=e^{-jk_{x,\rm inc}L}e^{-\frac{j2\pi n}{L}L}=e^{-jk_{x,\rm inc}L}.
\end{equation}
The field is therefore \emph{strictly} periodic (i.e., exact repetition without any phase change) only when $e^{-jk_{x,\rm inc}L}=1$, corresponding to the incident angles
\begin{equation}
  k_{x,\rm inc}L = 2n\pi \rightarrow  \phi_{\rm inc}=\sin^{-1}\left(\frac{n\lambda_0}{L}\right),
    \quad\left|\frac{n\lambda_0}{L}\right|\leq1.
\label{eq:periodic_angle}
\end{equation}
For other incident angles, the fields at $x=-L/2$ and $x=L/2$ differ in phase, resulting in a phase discontinuity which is not accounted for by strict periodicity. 

Nevertheless, a general incident field (e.g., that of a line source) can contain multiple transverse wavenumbers (based on the plane wave spectrum expansion) and therefore cannot be represented by a single spectral shift $k_{x,0}$. In our DFT based approach, the sampled arbitrary field is expanded in the DFT basis, with transverse wavenumbers $k_{x,n}=2\pi n/L$. 

Herein, we aim to justify that this approximation (i.e., use of $k_{x,n}=2\pi n/L$ for arbitrary incident fields) is reasonable for large-aperture metasurfaces. Let us denote the metasurface aperture length by $L$. Increasing $L$ increases the number of $\phi_{\rm inc}$ values that meet the condition in~(\ref{eq:periodic_angle}). For those angles, the use of $k_{x,n}=2\pi n/L$ in the DFT-based approach will be equivalent to (\ref{eq:kx_floquet}). Based on the plane wave spectrum, the more angles meet this condition, the more accurate this approach is. That is why we chose large apertures ($L=10.1\lambda_0$) in this work. The validity of this DFT-based approach was tested against an independent  solver, known as the IE-GSTC, which is capable of simulating the finite aperture of metasurfaces without any periodicity assumption.

Additionally, as an alternative, zero padding can be used to reduce the periodic boundary effect. Embedding the physical aperture in a computational domain of length $L_{\rm pad}>L$ virtually increases the aperture.  However, in this case, part of the power can propagate from the physical aperture into the padded region (virtual part of the aperture). Truncating the propagated field back to the physical aperture excludes this power. Therefore, the resulting operator no longer satisfies the total power conservation condition imposed on the desired operator. For this reason, the present formulation uses a sufficiently large physical aperture without zero padding.

\section{Simplification of the Metasurface Operator for Local Metasurfaces}
\label{app:simplification}
To emphasize that we restrict ourselves to local metasurfaces in this appendix, we denote the property matrix $\mathbf X$ by $\mathbf X_{\rm loc}$. Based on~\eqref{eq:cayley}, the operator of a local metasurface, with the property matrix $\mathbf X_{\rm loc}$, is
\begin{equation}
\begin{aligned}
\Cay(\mathbf X_{\rm loc})&=
\begin{bmatrix}
    \bm{\Delta}^{-1}&\mathbf 0\\
    \mathbf 0&\bm{\Delta}^{-1}
\end{bmatrix}\\
&\quad\times
\begin{bmatrix}
    (\mathbf I-\mathbf G)^2-\mathbf U\mathbf V&-2j\mathbf U\\
    -2j\mathbf V&(\mathbf I+\mathbf G)^2-\mathbf U\mathbf V
\end{bmatrix},
\end{aligned}
\label{eq:cellcayley}
\end{equation}
where
\begin{equation}
    \bm{\Delta}=\mathbf I-\mathbf G^2+\mathbf U\mathbf V
\label{eq:delta}
\end{equation}
is diagonal and assumed to be invertible. Since each component is diagonal, the transformation acts independently at each cell. The corresponding $2\times2$ diagonal block for the $\ell$th unit cell can be written as
\begin{equation}
[\Cay(\mathbf X_{\rm loc})]_{\ell\ell}
=
\frac{1}{\delta_{\ell\ell}}
\begin{bmatrix}
A'_\ell & B'_\ell\\
C'_\ell & D'_\ell
\end{bmatrix},
\label{eq:C}
\end{equation}
where
\begin{equation}
\begin{aligned}
A'_\ell&=(1-\mathbf G(\ell,\ell))^2-\mathbf U(\ell,\ell)\mathbf V(\ell,\ell),\\
B'_\ell&=-2j\mathbf U(\ell,\ell),\\
C'_\ell&=-2j\mathbf V(\ell,\ell),\\
D'_\ell&=(1+\mathbf G(\ell,\ell))^2-\mathbf U(\ell,\ell)\mathbf V(\ell,\ell),\\
\delta_{\ell\ell}&=1-\mathbf G^2(\ell,\ell)+\mathbf U(\ell,\ell)\mathbf V(\ell,\ell).
\end{aligned}
\label{eq:eachblocak}
\end{equation}
The determinant will then be
\begin{equation} \det\!\left([\Cay(\mathbf X_{\rm loc})]_{\ell\ell}\right) =1.
\label{eq:detC}
\end{equation}
Hence, the $2\times2$ field transformation matrix associated with each cell of a local reciprocal and lossless metasurface has unit determinant. This is because the block $[\Cay(\mathbf X_{\rm loc})]_{\ell\ell}$ can be interpreted as the \emph{inverse} of the $ABCD$ matrix\footnote{Note that the $ABCD$ matrix is typically defined with respect to $E_z$ and $H_x$ in our 2D TE problem; however, our formulation here is with respect to $E_z$ and $\eta_0H_x$ as noted in (\ref{eq:field_samples}).} of the $\ell$th unit cell (as noted in Section~\ref{subsec:matrixnotation}), whose determinant is unity due to reciprocity.

\section{Derivation of the Homogeneous-Gap Propagation Operator}
\label{app:gap}
For the 2D TE fields considered here ($\partial/\partial z=0$), the source-free Maxwell's equations under the $\exp(j\omega t)$ convention give for the tangential fields
\begin{equation}
\begin{aligned}
    \frac{\partial E_z}{\partial y}&=-j\omega\mu_0H_x,\\
    \frac{\partial H_x}{\partial y}&=\frac{1}{j\omega\mu_0}\frac{\partial^2E_z}{\partial x^2}-j\omega\varepsilon_0E_z.
\end{aligned}
\label{eq:gap_curl}
\end{equation}
We now utilize (\ref{eq:gap_curl}) in conjunction with the Fourier modes, see~\eqref{eq:dft}, of the normalized fields $e=E_z$ and $h=\eta_0H_x$. For the $n$th mode whose $x$-dependence is 
$e^{-jk_{x,n}x}$, the corresponding Fourier mode state vector satisfies
\begin{equation}
    \frac{\mathrm d\widetilde{\bm w}_n}{\mathrm dy}=\mathbf M_n\widetilde{\bm w}_n,\quad
    \mathbf M_n=
    \begin{bmatrix}
        0&-jk_0\\
        -j(k_0^2-k_{x,n}^2)/k_0&0
    \end{bmatrix},
\label{eq:gap_modal_generator}
\end{equation}
where $\widetilde{\bm w}_n=[\widetilde e_n\quad\widetilde h_n]^{\mathrm T}$ is the state vector of the $n$th Fourier mode. Since $\mathbf M_n$ is independent of $y$, the solution over a gap of thickness $d$ is
\begin{equation}
    \widetilde{\bm w}_n(y+d)=e^{\mathbf M_nd}\widetilde{\bm w}_n(y).
\label{eq:gap_modal_exponential}
\end{equation}
The modal matrix in~\eqref{eq:gap_modal_generator} satisfies
\begin{equation}
    \mathbf M_n^2=-k_{y,n}^2\Id,
\label{eq:gap_generator_square}
\end{equation}
where $k_{y,n}^2=k_0^2-k_{x,n}^2$. 

For each Fourier mode $n$, \eqref{eq:gap_modal_exponential} gives
$\widetilde{\mathbf T}_n(d)=e^{\mathbf M_n d}$.
Using~\eqref{eq:gap_generator_square}, we obtain
\begin{equation}
    e^{\mathbf M_nd}=\cos(k_{y,n}d)\Id+\,\frac{1}{k_{y,n}}\sin(k_{y,n}d)\mathbf M_n.
\label{eq:gap_exponential}
\end{equation}
Substituting~\eqref{eq:gap_modal_generator} into~\eqref{eq:gap_exponential} gives the modal propagation matrix as
\begin{equation}
\Tm_n(d)=
\begin{bmatrix}
    \cos(k_{y,n}d)&-j\frac{1}{\widehat Y_n}\sin(k_{y,n}d)\\
    -j\widehat Y_n\sin(k_{y,n}d)&\cos(k_{y,n}d)
\end{bmatrix},
\label{eq:abcd}
\end{equation}
where (similar to \cite[Eq. 12]{ItohAdmittance})
\begin{equation}
\widehat Y_n=\frac{k_{y,n}}{k_0}.
    \label{eq:Yhat}
\end{equation}
This expression applies to both propagating and evanescent modes, including the grazing limit $k_{y,n}=0$. Its determinant is
\begin{equation}
    \det\left(\Tm_n(d)\right)=\cos^2(k_{y,n}d)+\sin^2(k_{y,n}d)=1.
\label{eq:gap_modal_det}
\end{equation}
Here, $\Tm_n(d)$ maps the modal fields in the direction of increasing $y$, while $\Tm_n^{-1}(d)=\Tm_n(-d)$ maps them in the opposite direction using the same field-component convention.

Since each mode propagates independently, the modal propagation matrices in~\eqref{eq:abcd} are assembled as
\begin{equation}
\setlength{\arraycolsep}{2pt}
\Tm(d)\!=\!
\begin{bmatrix}
    \diag\!\big(\cos(k_{y,n}d)\big)&
    -j\diag\!\big(\frac{1}{\widehat Y_n}\sin(k_{y,n}d)\big)\\
    -j\diag\!\big(\widehat Y_n\sin(k_{y,n}d)\big)&
    \diag\!\big(\cos(k_{y,n}d)\big)
\end{bmatrix}.
\label{eq:gap_modal_assembly}
\end{equation}
Here, $\diag(\cdot)$ forms a diagonal matrix and contains the corresponding quantity evaluated over all Fourier modes. That is, in each $\diag(\cdot)$, $n$ varies according to (\ref{eq:kx_grid}). (On the other hand, the expression for $\Tm_n(d)$ has a fixed $n$.)

Based on the DFT matrix $\Fb$ in~\eqref{eq:dft} and its unitary property in~\eqref{eq:dft_unitarity}, we define the $\Qb$ matrix as
\begin{equation}
    \Qb=
    \begin{bmatrix}
        \Fb&\mathbf 0\\
        \mathbf 0&\Fb
    \end{bmatrix},\qquad
    \Qb\Qb^{\mathrm H}=\Id.
\label{eq:block_fourier}
\end{equation}
Then, based on (\ref{eq:T_spatial}), the spatial-domain propagation matrix can be found as
\begin{equation}
    \Tg(d)=\Qb^{\mathrm H}\Tm(d)\Qb=
    \begin{bmatrix}
        \mathbf R&-j\mathbf S\\
        -j\mathbf Z&\mathbf R
    \end{bmatrix},
\label{eq:gap_similarity}
\end{equation}
where
\begin{equation}
\begin{aligned}
    \mathbf R&=\Fb^{\mathrm H}\diag(\cos(k_{y,n}d))\Fb,\\
    \mathbf S&=\Fb^{\mathrm H}\diag(\frac{1}{\widehat Y_n} \sin(k_{y,n}d))\Fb,\\
    \mathbf Z&=\Fb^{\mathrm H}\diag(\widehat Y_n\sin(k_{y,n}d))\Fb.
\end{aligned}
\label{eq:gap_RSU}
\end{equation}
This completes the derivation of $\Tg(d)$, which is well known but presented herein for the sake of completeness.

Let us also consider two consecutive sections of the same homogeneous medium (e.g., air). The modal propagation matrices satisfy
\begin{equation}
\begin{aligned}
    \Tm_n(d_1)\Tm_n(d_2)
    &=e^{\mathbf M_nd_1}e^{\mathbf M_nd_2}\\
    &=e^{\mathbf M_n(d_1+d_2)}\\
    &=\Tm_n(d_1+d_2).
\end{aligned}
\label{eq:gap_modal_semigroup}
\end{equation}
Since $\Qb\Qb^{\mathrm H}=\Id$, the spatial-domain
propagation matrices also satisfy
\begin{equation}
\begin{aligned}
    \Tg(d_1)\Tg(d_2)
    &=\Qb^{\mathrm H}\Tm(d_1)\Qb
      \Qb^{\mathrm H}\Tm(d_2)\Qb\\
    &=\Qb^{\mathrm H}\Tm(d_1+d_2)\Qb\\
    &=\Tg(d_1+d_2).
\end{aligned}
\label{eq:gap_spatial_semigroup}
\end{equation}
Thus, as expected, dividing a homogeneous gap into consecutive sections does not change the overall propagation operator.

\section{Example of a nonlocal operator realizable by a three-metasurface cascade but not by a two-metasurface cascade}
\label{app:example}
This appendix completes the discussion presented in Section~\ref{sec:strict} by constructing a reciprocal, lossless, and passive three-metasurface cascade operator $\Acas_3$ that \emph{cannot} be realized by any two-metasurface cascade with the same discretization and total separation $d_{\rm tot}$. Herein, $d$ denotes the separation between two consecutive metasurfaces as shown in Fig.~\ref{fig:setup}. For the three-metasurface cascade, $d=d_{\rm tot}/2$ as shown in Fig.~\ref{fig:unitcellmapping3}.

Consider the following example: choose all three local metasurfaces to be identical and uniform by setting $\mathbf G=\mathbf 0$ and $\mathbf U=\mathbf V=\Id_{N_c}$ in~\eqref{eq:blocks} where subscript $N_c$ emphasizes the $N_c\times N_c$ dimension of the identity matrix. Based on~\eqref{eq:X}, this corresponds to $\chi_{\rm ee}=\chi_{\rm mm}=2/k_0$ and $\chi_{\rm em}=\chi_{\rm me}=0$ at every unit cell. Thus, all three metasurfaces are reciprocal, lossless, and passive. Subsequently, according to (\ref{eq:cellcayley}), the metasurface operator for each of these three metasurfaces will become
\begin{equation}
\Cay^{(1)}=\Cay^{(2)}=\Cay^{(3)}=\Cay=
\begin{bmatrix}
    \mathbf 0&-j\Id_{N_c}\\
    -j\Id_{N_c}&\mathbf 0
\end{bmatrix}\in \mathbb{C}^{2N_c \times 2N_c}.
\label{eq:balanced_sheets}
\end{equation}

Let us now consider the cascaded metasurface operator $\Acas_3$ from~\eqref{eq:A3}. Substituting~\eqref{eq:gap_similarity} into~\eqref{eq:A3} yields
\begin{equation}
    \Acas_3 =\Cay\,(\Qb^{\mathrm H}\Tm_{1/2}\Qb)\Cay(\Qb^{\mathrm H}\Tm_{1/2}\Qb)\Cay,
    \label{eq:A3again}
\end{equation}
where $\Tm_{1/2} =\Tm{(d_{\rm tot}/2)}$. Since $\Fb\Fb^{\mathrm H}=\Id_{N_c}$, it can be shown that
\begin{equation}
    \Qb\Cay\Qb^{\mathrm H}=\Cay.
    \label{eq:cayIdentity}
\end{equation}
Thus,~\eqref{eq:A3again} simplifies to
\begin{equation}
    \Acas_3 =\Cay\,\Qb^{\mathrm H}\underbrace{\Tm_{1/2}\Cay\Tm_{1/2}}_{\widetilde{\mathbf W}}\Qb\,\Cay.
    \label{eq:A3moreover}
\end{equation}
Following~\eqref{eq:gap_similarity}, ${\mathbf W}$ in the spatial domain can be expressed as
\begin{equation}
    \mathbf W=\Qb^{\mathrm H}\widetilde{\mathbf W}\Qb.
    \label{eq:WSpatial}
\end{equation}
Thus, \eqref{eq:A3moreover} can be written as
\begin{equation}
    \Acas_3 =\Cay\mathbf W\Cay.
    \label{eq:A3inaddition}
\end{equation}
For the $(\ell,\ell)$ block, similar to~\eqref{eq:sandwich}, we have
\begin{equation}
    \big[\Acas_3\big]_{\ell\ell}
    =[\Cay]_{\ell\ell}\,[\mathbf W]_{\ell\ell}\,[\Cay]_{\ell\ell}
    =\mathbf B\,[\mathbf W]_{\ell\ell}\,\mathbf B,
\label{eq:balanced_average}
\end{equation}
where $\mathbf B$ represents the field transformation matrix (i.e., inverse $ABCD$ matrix) for the $\ell$th unit cell at both input and output metasurfaces. From~\eqref{eq:balanced_sheets}, $\mathbf B$ is given by\footnote{In this example, the operation of each unit cell resembles that of a quarter-wavelength transmission line. This is further confirmed by noting that $\mathbf B^2=-\Id_2$, resembling the operation of a half-wavelength transmission line.}
\begin{equation}
    \mathbf B=[\Cay]_{\ell\ell}=\begin{bmatrix}0&-j\\-j&0\end{bmatrix} \in \mathbb{C}^{2\times 2}.
\end{equation}
Since $\det(\mathbf B)=1$ by reciprocity, (\ref{eq:balanced_average}) gives
\begin{equation}
    \det([\Acas_3]_{\ell\ell})=\det([\mathbf W]_{\ell\ell}).
    \label{eq:firstDet}
\end{equation}

Next, we evaluate $[\mathbf W]_{\ell\ell}$ in~\eqref{eq:firstDet} explicitly. Since each block of $\widetilde{\mathbf T}$ in (\ref{eq:gap_modal_assembly}) and $\mathbf C$ in (\ref{eq:balanced_sheets}) is diagonal, the same holds for their product $\widetilde{\mathbf W}$ in (\ref{eq:A3moreover}), giving
\begin{equation}
\widetilde{\mathbf W}=
\begin{bmatrix}
    \diag(\widetilde w_{11,n}) & \diag(\widetilde w_{12,n})\\
    \diag(\widetilde w_{21,n}) & \diag(\widetilde w_{22,n})
\end{bmatrix},
\label{eq:Wtilde_blocks}
\end{equation}
where in each $\diag(\cdot)$, $n\in\mathcal{N}$ varies according to (\ref{eq:kx_grid}). Now, if we fix $n$ to a specific number within $\mathcal{N}$, we arrive at $\widetilde{\mathbf W}_n$ which is a $2\times2$ matrix as
\begin{equation}
\widetilde{\mathbf W}_n=
\begin{bmatrix}
    \widetilde w_{11,n} & \widetilde w_{12,n}\\
    \widetilde w_{21,n} & \widetilde w_{22,n}
\end{bmatrix}
=\Tm_{1/2,n}\,\mathbf B\,\Tm_{1/2,n}.
\label{eq:balanced_W}
\end{equation}
Noting that $\det(\mathbf B)=1$ and $\det(\Tm_{1/2,n}) =1$ from~\eqref{eq:gap_modal_det}, we have $\det(\widetilde{\mathbf W}_n) = 1$.
The spatial-domain $\mathbf W$ in~\eqref{eq:WSpatial} can be rewritten as
\begin{equation}
\mathbf W=
\begin{bmatrix}
    \Fb^{\mathrm H}\diag(\widetilde w_{11,n})\Fb & \Fb^{\mathrm H}\diag(\widetilde w_{12,n})\Fb\\
    \Fb^{\mathrm H}\diag(\widetilde w_{21,n})\Fb & \Fb^{\mathrm H}\diag(\widetilde w_{22,n})\Fb
\end{bmatrix}.
\label{eq:W_spatial}
\end{equation}
From~\eqref{eq:dft}, $|\Fb(n,\ell)|^2=1/N_c$ for every mode $n$ and unit cell $\ell$. Therefore, the $(\ell,\ell)$ diagonal entry of each $N_c\times N_c$ block in~\eqref{eq:W_spatial} is
\begin{equation}
\begin{aligned}
    \big[\Fb^{\mathrm H}\diag(\widetilde w_{ij,n})\Fb\big](\ell,\ell)
    &=\sum_{n\in\mathcal N}|\Fb(n,\ell)|^2\widetilde w_{ij,n}\\
    &=\frac{1}{N_c}\sum_{n\in\mathcal N}\widetilde w_{ij,n},
\end{aligned}
\end{equation}
for $i,j\in\{1,2\}$. Assembling these four entries at cell $\ell$ yields 
\begin{equation}
    [\mathbf W]_{\ell\ell}=\overline{\mathbf W}=\frac{1}{N_c}\sum_{n\in\mathcal N}\widetilde{\mathbf W}_n.
    \label{eq:Wll}
\end{equation}
Therefore (\ref{eq:firstDet}) becomes
\begin{equation}
    \det([\Acas_3]_{\ell\ell})=\det(\overline{\mathbf W}).
    \label{eq:secondDet}
\end{equation}

We then evaluate $\det(\overline{\mathbf W})$.
In this case, the $2\times2$ determinant identity is employed with $\det(\mathbf P+\mathbf Q)=\det\mathbf P+\det\mathbf Q+\tr[\adj(\mathbf P)\mathbf Q]$, where $\adj(\cdot)$ and $\tr(\cdot)$ denote the adjugate and trace, respectively. Writing $\widetilde{\mathbf W}_n=\overline{\mathbf W}+(\widetilde{\mathbf W}_n-\overline{\mathbf W})$ gives the determinant as
\begin{equation}
\begin{aligned}
    \det(\widetilde{\mathbf W}_n)
    &=\det(\overline{\mathbf W})+\det\big(\widetilde{\mathbf W}_n-\overline{\mathbf W}\big)\\
    &\quad+\tr\!\Big[\adj(\overline{\mathbf W})\big(\widetilde{\mathbf W}_n-\overline{\mathbf W}\big)\Big].
\end{aligned}
\end{equation}
Averaging both sides over all $n\!\in\!\mathcal N$, and noting that $\sum_{n\in\mathcal N}(\widetilde{\mathbf W}_n-\overline{\mathbf W})=\mathbf 0$, and $\det(\overline{\mathbf W})$ does not depend on modes, we arrive at
\begin{equation}
    1=\det(\overline{\mathbf W})+\frac{1}{N_c}\sum_{n\in\mathcal N}\det\big(\widetilde{\mathbf W}_n-\overline{\mathbf W}\big).
\label{eq:balanced_identity}
\end{equation}

In the next step, we evaluate $\widetilde{\mathbf W}_n-\overline{\mathbf W}$ by expanding $\widetilde{\mathbf W}_n$ for small $d$ using Taylor expansion.  From~\eqref{eq:gap_modal_exponential}, we obtain
\begin{equation}
    \Tm_{1/2,n}=\Id_2+d\mathbf M_n+\mathcal{O}(d^2),
    \label{eq:T_Taylor}
\end{equation}
where $\mathbf M_n$ is obtained in~\eqref{eq:gap_modal_generator} and $\mathcal{O}$ denotes the standard big-O notation. Substituting~\eqref{eq:T_Taylor} into~\eqref{eq:balanced_W} yields
\begin{equation}
    \widetilde{\mathbf W}_n=\mathbf B-d\left(k_0+\frac{k_{y,n}^2}{k_0}\right)\Id_2+\mathcal{O}(d^2).
\label{eq:balanced_expansion}
\end{equation}
Subtracting the average $\overline{\mathbf W}$ from~\eqref{eq:balanced_expansion} cancels the mode-independent terms $\mathbf B$ and $-dk_0\Id_2$, leaving
\begin{equation}
    \widetilde{\mathbf W}_n-\overline{\mathbf W}=-\frac{d}{k_0}\big(k_{y,n}^2-\mu\big)\Id_2+\mathcal{O}(d^2),
\end{equation}
where $\mu=\frac{1}{N_c}\sum_{n\in\mathcal N}k_{y,n}^2$. Taking the determinant and
averaging over all $n\in\mathcal N$ yields
\begin{equation}
    \frac{1}{N_c}\sum_{n\in\mathcal N}\det\big(\widetilde{\mathbf W}_n-\overline{\mathbf W}\big) 
    = \frac{d^2}{{k_0^2}}(\nu-\mu^2)+\mathcal{O}(d^3),
\end{equation}
where $\nu=\frac{1}{N_c}\sum_{n\in\mathcal N}k_{y,n}^4$. Note that $k_{y,n}^2=k_0^2-k_{x,n}^2$ is real for all $n\in\mathcal N$. For $N_c\ge 2$, the retained modes in~\eqref{eq:kx_grid} include both $k_{x,0}=0$ and at least one nonzero $k_{x,n}$, so the values of $k_{y,n}^2$ are not all equal and $\nu-\mu^2>0$. 
Substituting this result into~\eqref{eq:balanced_identity} and~\eqref{eq:secondDet} gives
\begin{equation}
    \det\big([\Acas_3]_{\ell\ell}\big)=1-\frac{\nu-\mu^2}{k_0^2}d^2+\mathcal{O}(d^3).
\label{eq:balanced_violation}
\end{equation}

Using \eqref{eq:balanced_violation}, we can now compare the three-metasurface determinant with that of a two-metasurface cascade over the same total separation $d_{\rm tot}=2d$. Based on~\eqref{eq:two_layer_det}, any two-metasurface cascade must satisfy $\det([\Acas_2]_{\ell\ell})=\det([\Tg(d_{\rm tot})]_{\ell\ell})$. Applying the same $(\ell,\ell)$ block evaluation as in~\eqref{eq:W_spatial}-\eqref{eq:Wll} to $\Tg(d_{\rm tot})=\Tg(2d)=\Qb^{\mathrm H}\Tm(2d)\Qb$ in~\eqref{eq:gap_similarity} gives
\begin{equation}
    [\Tg(d_{\rm tot})]_{\ell\ell}=\overline{\mathbf T}=\frac{1}{N_c}\sum_{n\in\mathcal N}\Tm_n(2d),
\end{equation}
where $\det(\Tm_n(2d))=1$ by~\eqref{eq:gap_modal_det}, so~\eqref{eq:balanced_identity} applies to $\overline{\mathbf T}$ as well. From~\eqref{eq:T_Taylor} and~\eqref{eq:gap_modal_generator}, $\Tm_n(2d)=\Id_2+2d\mathbf M_n+\mathcal{O}(d^2)$.
Since only the $(2,1)$ entry of $\mathbf M_n$ depends on $n$, subtracting the average $\overline{\mathbf T}$ therefore cancels the $\mathcal{O}(d)$ terms in the remaining three entries, yielding
\begin{equation}
\Tm_n(2d)-\overline{\mathbf T}
=2d
\begin{bmatrix}
    0 & 0\\
    -j(k_{y,n}^2-\mu)/k_0 & 0
\end{bmatrix}
+\mathcal{O}(d^2).
\end{equation}
Because the $(1,1)$, $(1,2)$, and $(2,2)$ entries are $\mathcal{O}(d^2)$ while the $(2,1)$ entry is $\mathcal{O}(d)$, its determinant is $\mathcal{O}(d^3)$. Inserting this into~\eqref{eq:balanced_identity} yields
\begin{equation} \label{eq:94}
\det\big([\Acas_2]_{\ell\ell}\big)
=\det\big([\Tg(d_{\rm tot})]_{\ell\ell}\big)
=1+\mathcal{O}(d^3).
\end{equation}
Comparing this two-metasurface determinant with the three-metasurface determinant in~\eqref{eq:balanced_violation} shows that for all sufficiently small positive $d_{\rm tot}$, $\det([\Acas_3]_{\ell\ell})$ differs from $\det([\Acas_2]_{\ell\ell})$ as well as from unity. Thus, $\Acas_3$ violates both~\eqref{eq:two_layer_det} and~\eqref{eq:detC}, meaning it is a nonlocal operator that cannot be realized by two local metasurfaces.

It remains to verify that the equivalent nonlocal property matrix $\mathbf X_{\rm nonloc}$ in~\eqref{eq:Xrecovery} is finite, which requires $\Id_{2N_c}+\Acas_3$ to be invertible. At $d_{\rm tot}=0$, we have $\Acas_3(0)=\Cay^3$, whose diagonal cell blocks are $\mathbf B^3=-\mathbf B$. Each diagonal cell block of $\Id_{2N_c}+\Acas_3(0)$ is therefore $\Id_2-\mathbf B$ with $\det(\Id_2-\mathbf B)=2$, giving
\begin{equation}
    \det\big(\Id_{2N_c}+\Acas_3(0)\big)=\big[\det(\Id_2-\mathbf B)\big]^{N_c}=2^{N_c}>0.
\end{equation}
By continuity, $\Id_{2N_c}+\Acas_3$ remains invertible
for all sufficiently small positive $d_{\rm tot}$.
Hence, the equivalent nonlocal property matrix in~\eqref{eq:Xrecovery}
is finite. For each such separation, the three nontrivial
metasurfaces in~\eqref{eq:balanced_sheets} give $\Acas_3\in\mathcal A_3$,
whereas \eqref{eq:balanced_violation} and \eqref{eq:94} show that $\Acas_3$ violates
the necessary condition~\eqref{eq:two_layer_det} for membership in
$\mathcal A_2$. Thus,
$\mathcal A_3\setminus\mathcal A_2\neq\varnothing$ where `$\setminus$' and $\varnothing$ denote the set difference and the empty set, respectively.

Finally, the above result has been established only for sufficiently small positive separations $d_{\rm tot}$. To extend this conclusion to general separations $d_{\rm tot}>0$, recall that our proof requires three quantities to be nonzero: (i) $\det([\Acas_3]_{\ell\ell})-1$ (so that $\Acas_3$ is nonlocal), (ii) $\det([\Acas_3]_{\ell\ell})-\det([\Tg(d_{\rm tot})]_{\ell\ell})$ (so that $\Acas_3$ cannot be realized by two local metasurfaces), and (iii) $\det(\Id_{2N_c}+\Acas_3)$ (so that $\mathbf X_{\rm nonloc}$ is finite). Because the modal propagation operator $\Tm_n(d)=e^{\mathbf M_n d}$ in~\eqref{eq:gap_modal_exponential} (with $d=d_{\rm tot}/2$) depends analytically on $d_{\rm tot}$, all three determinant expressions are analytic functions of $d_{\rm tot}$ for a fixed discretization and frequency. Since we already showed that all three expressions are nonzero for small positive $d_{\rm tot}$, none of them is identically zero. Because a nonzero analytic function can vanish only at isolated points, the same three-metasurface construction
establishes $\mathcal A_3\setminus\mathcal A_2\neq
\varnothing$ for all positive separations $d_{\rm tot}$
except possibly at isolated values.

\section{Analytical Jacobian of the Cascade Operator}
\label{app:jacobian}
This appendix derives the analytical Jacobian used in~\eqref{eq:nlls}, starting from the derivative of the local metasurface transformation in~\eqref{eq:cayley}. In the remainder of this appendix, all $\mathbf X$ are the property matrices of local metasurfaces as defined in (\ref{eq:blocks2}).

For a real design parameter $\theta_i$, the derivative of the inverse matrix is
\begin{equation}
    \frac{\partial(\Id+\mathbf X)^{-1}}{\partial\theta_i}=-(\Id+\mathbf X)^{-1}\frac{\partial\mathbf X}{\partial\theta_i}(\Id+\mathbf X)^{-1}.
\label{eq:inverse_derivative}
\end{equation}
Applying the product rule to $\Cay(\mathbf X)$ gives
\begin{equation}
\begin{aligned}
    \frac{\partial\Cay(\mathbf X)}{\partial\theta_i}&=\frac{\partial(\Id+\mathbf X)^{-1}}{\partial\theta_i}(\Id-\mathbf X)+(\Id+\mathbf X)^{-1}\frac{\partial(\Id-\mathbf X)}{\partial\theta_i}\\
    &=-(\Id+\mathbf X)^{-1}\frac{\partial\mathbf X}{\partial\theta_i}\left[\Id+\Cay(\mathbf X)\right].
\end{aligned}
\label{eq:dC}
\end{equation}
For a parameter $\theta_i$ associated with the $m$th metasurface, the cascade operator can be written as
\begin{equation}
    \Acas=\mathbf L_m\Cay(\mathbf X^{(m)})\mathbf R_m,
\label{eq:jac_prefix_suffix}
\end{equation}
where $\mathbf L_m$ and $\mathbf R_m$ contain the gap and metasurface transformations following and preceding the $m$th metasurface, respectively, with $\mathbf L_M=\mathbf R_1=\Id_{2N_c}$. Since $\mathbf L_m$ and $\mathbf R_m$ are independent of $\theta_i$, differentiation gives
\begin{equation}
    \frac{\partial\Acas}{\partial\theta_i}=
    -\mathbf L_m(\Id+\mathbf X^{(m)})^{-1}
    \frac{\partial\mathbf X^{(m)}}{\partial\theta_i}
    \left[\Id+\Cay(\mathbf X^{(m)})\right]\mathbf R_m.
\label{eq:dP}
\end{equation}

For each local metasurface, the derivatives of the surface operator are sparse. Let $\bm\xi_\ell$ denote an $N_c\times N_c$ matrix with a one at entry $(\ell,\ell)$ and zeros elsewhere. Using the local diagonal parameterization in~\eqref{eq:blocks2}, the derivatives with respect to the surface parameters are
\begin{equation}
\begin{aligned}
\frac{\partial\mathbf X^{(m)}}{\partial g_\ell^{(m)}}
&=\begin{bmatrix}
    \bm\xi_\ell&\mathbf 0\\
    \mathbf 0&-\bm\xi_\ell
\end{bmatrix},\\
\frac{\partial\mathbf X^{(m)}}{\partial u_\ell^{(m)}}
&=\begin{bmatrix}
    \mathbf 0&j\bm\xi_\ell\\
    \mathbf 0&\mathbf 0
\end{bmatrix},\\
\frac{\partial\mathbf X^{(m)}}{\partial v_\ell^{(m)}}
&=\begin{bmatrix}
    \mathbf 0&\mathbf 0\\
    j\bm\xi_\ell&\mathbf 0
\end{bmatrix}.
\end{aligned}
\label{eq:jac_sparse_basis}
\end{equation}
Each derivative contains at most two nonzero entries. The matrix factors in~\eqref{eq:dP} can therefore be reused when evaluating the derivatives for all $3N_c$ parameters of the same metasurface.

Since the desired operator $\mathbf A_{\textrm{nonloc}}$ is independent of the design parameters, the $i$th column of the Jacobian associated with the real-valued residual in~\eqref{eq:residual} is
\begin{equation}
[\mathbf J_r](:,i)=\frac{1}{\norm{\mathbf A_{\textrm{nonloc}}}_F}
\begin{bmatrix}
    \operatorname{vec}\!\left(\operatorname{Re}\left\{\dfrac{\partial\Acas}{\partial\theta_i}\right\}\right)\\
    \operatorname{vec}\!\left(\operatorname{Im}\left\{\dfrac{\partial\Acas}{\partial\theta_i}\right\}\right)
\end{bmatrix}.
\label{eq:jac_real_residual}
\end{equation}
Since $\Acas\in\mathbb C^{2N_c\times2N_c}$, it contains $4N_c^2$ complex entries. Separating the real and imaginary parts gives a residual vector with $8N_c^2$ real entries, which determines the number of rows of the Jacobian. 
The cascade has $3MN_c$ real design parameters,
which determine the number of columns of the Jacobian.
Hence, $\mathbf J_r\in\mathbb R^{8N_c^2\times3MN_c}$. This analytical Jacobian is supplied to MATLAB's \texttt{lsqnonlin} to improve the computational efficiency.

\section{DFT-Based Reflection and Transmission Calculation}
\label{app:scattering}
Once the overall cascade operator is obtained, the reflected and transmitted fields can be determined for a given incident field. Let `$-$' and `$+$' denote the input and output sides of the metasurface cascade, respectively. Based on~\eqref{eq:acas}, the field relation is
\begin{equation}
    \bm w^+_M=\Acas\bm w^-_1,\qquad 
    \Acas=
    \begin{bmatrix}
        \mathbf A_{11}&\mathbf A_{12}\\
        \mathbf A_{21}&\mathbf A_{22}
    \end{bmatrix},
\label{eq:scattering_abcd}
\end{equation}
where $\mathbf A_{ij}\in\mathbb C^{N_c\times N_c}$. For simplicity of our notation in this appendix, we simply denote $\bm w^+_M=\Acas\bm w^-_1$ by $\bm w^+=\Acas\bm w^-$.

Since all regions are in free space and the illumination is only from the input side, the input and output fields can be represented as (similar to \cite[Eqs. 18, 21]{GuptaSpatiallyDispersive3})
\begin{equation}
\begin{aligned}
    \bm e^-&=\bm e_{\rm inc}^-+\bm e_{\rm ref}^-\quad,&
    \bm h^-&=\bm h_{\rm inc}^--\Yb\bm e_{\rm ref}^-,\\
    \bm e^+&=\bm e_{\rm tr}^+\quad,&
    \bm h^+&=\Yb\bm e_{\rm tr}^+,
\end{aligned}
\label{eq:scattering_waves}
\end{equation}
where $\Yb$ is the spatial-domain admittance 
operator. It is obtained from the normalized TE modal admittances as
\begin{equation}
    \Yb=\Fb^{\mathrm H}\diag\!\left(\widehat Y_n\right)\Fb,\qquad n\in {\mathcal N}
\label{eq:port_admittance}
\end{equation}
where $\widehat Y_n$ is defined in (\ref{eq:Yhat}), with the modes in~\eqref{eq:kx_grid} applied for both propagating and evanescent modes. The incident fields are specified by the excitation.
Note that the incident electric and magnetic fields at the input side of the cascade are sampled with the $p$th element of their discretized forms being
\begin{equation}
\begin{aligned}
    \bm e_{\rm inc}^-(p)&=E_0e^{-jk_0x_p\sin\phi_{\rm inc}},\\
    \bm h_{\rm inc}^-(p)&=\cos\phi_{\rm inc}E_0e^{-jk_0x_p\sin\phi_{\rm inc}},
\end{aligned}
\label{eq:incident_plane_wave}
\end{equation}
where $p=1,\ldots,N_c$ and $E_0$ is the incident electric field amplitude.

Substituting~\eqref{eq:scattering_waves} into~\eqref{eq:scattering_abcd} and collecting the unknown reflected and transmitted fields gives
\begin{equation}
\begin{bmatrix}
\mathbf I & \mathbf A_{12}\mathbf Y-\mathbf A_{11}\\
\mathbf Y & \mathbf A_{22}\mathbf Y-\mathbf A_{21}
\end{bmatrix}
\begin{bmatrix}
\bm e_{\rm tr}^+\\
\bm e_{\rm ref}^-
\end{bmatrix}
=
\begin{bmatrix}
\mathbf A_{11}&\mathbf A_{12}\\
\mathbf A_{21}&\mathbf A_{22}
\end{bmatrix}
\begin{bmatrix}
\bm e_{\rm inc}^-\\
\bm h_{\rm inc}^-
\end{bmatrix}.
\label{eq:scattering_solution}
\end{equation}
Provided that the matrix on the left-hand side is invertible, the reflected and transmitted fields can be solved.\footnote{It should be noted that this solution is subject to the limitation described in Appendix~\ref{app:kx0}, which can be alleviated when the aperture size of the metasurface is large. That is why in our examples, the aperture size is electrically large  ($10.1\lambda_0$). To ensure the reliability of the solution under this approximation, we have also used IE-GSTC solver which does not suffer from this limitation.}

The incident, reflected, and transmitted powers through the sampled aperture are calculated based on the normal time-averaged Poynting vectors shown as
\begin{equation}
\begin{aligned}
    P_{\rm inc}
    &=\frac{\Delta x}{2\eta_0}
    \operatorname{Re}\!\left\{
    (\bm e_{\rm inc}^-)^{\rm H}\bm h_{\rm inc}^-
    \right\},\\
    P_{\rm ref}
    &=\frac{\Delta x}{2\eta_0}
    \operatorname{Re}\!\left\{
    (\bm e_{\rm ref}^-)^{\rm H}\Yb\bm e_{\rm ref}^-
    \right\},\\
    P_{\rm tr}
    &=\frac{\Delta x}{2\eta_0}
    \operatorname{Re}\!\left\{
    (\bm e_{\rm tr}^+)^{\rm H}\Yb\bm e_{\rm tr}^+
    \right\}.
\end{aligned}
\label{eq:scattering_powers}
\end{equation}
Note that because the reflected magnetic field in~\eqref{eq:scattering_waves} is $\bm h_{\rm ref}^-=-\Yb\bm e_{\rm ref}^-$, using $\Yb\bm e_{\rm ref}^-$ in~\eqref{eq:scattering_powers} corresponds to \emph{positive-valued} power flow into the bottom half-space ($y<0$ in Fig.~\ref{fig:setup}). The reflection and transmission power fractions are defined as
\begin{equation}
    \mathcal R=\frac{P_{\rm ref}}{P_{\rm inc}},
    \qquad
    \mathcal T=\frac{P_{\rm tr}}{P_{\rm inc}}.
\label{eq:scattering_power_fractions}
\end{equation}
\section*{Acknowledgment}
The authors would like to acknowledge the financial support of Canada's New Frontiers in Research Fund (NFRF) Exploration Grant (NFRFE-2024-00536). ChatGPT was used to assist with intermediate mathematical steps in Appendix~\ref{app:example}. In this appendix, the underlying idea and proof strategy were developed by the authors; these mathematical steps were verified, and the authors take full responsibility for their correctness.

\bibliographystyle{IEEEtran}
\bibliography{IEEEabrv, myref}
\end{document}